# Strain-Driven Phase Transitions and Morphotropic States in $CuInP_2Se_6$ Thin Films

Anna N. Morozovska[1*], Eugene A. Eliseev[2], Rahul Rao[3], Michael A. Susner[3], Yulian M. Vysochanskii[4], Venkatraman Gopalan[5], Long-Qing Chen[5†], and Dean R. Evans[6‡]

[1] Institute of Physics, National Academy of Sciences of Ukraine, 46, pr. Nauky, 03028 Kyiv, Ukraine

[2] Frantsevich Institute for Problems in Materials Science, National Academy of Sciences of

[3] Air Force Research Laboratory Wright Patterson AFB, OH 45433

[4] Institute of Solid-State Physics and Chemistry, Uzhhorod University, 88000 Uzhhorod, Ukraine

[5] Department of Materials Science and Engineering, Pennsylvania State University, University Park, PA 16802, USA

[6] Zone 5 Technologies, Special Projects, San Luis Obispo CA 93401, USA

## Abstract

Strain- and size-driven phase transitions, including reentrant phases and morphotropic phase boundaries, in epitaxial van der Waals $CuInP_2Se_6$ thin films are studied theoretically using the Landau–Ginzburg–Devonshire formalism. We analyze how misfit strain resulting from film–substrate lattice mismatch and finite-size effects reshape the phase diagrams and order parameters of $CuInP_2Se_6$ films and examine the resulting domain configurations within reentrant phases and morphotropic states. We show that misfit strain governs the competition between polar and antipolar order in epitaxial $CuInP_2Se_6$ thin films: antipolar ordering prevails under large compressive misfit strain; polar ordering dominates under large tensile misfit strain; and ferrielectric states, coexisting orderings, and reentrant phases and morphotropic states emerge at small and intermediate misfit strain. Film thickness controls the crossover between antipolar and polar states in $CuInP_2Se_6$ films subjected to intermediate compressive misfit strain: antipolar ordering prevails at small thicknesses due to strong depolarization fields and unrelaxed compressive misfit strain, whereas polar ordering becomes dominant in thicker films as depolarization fields weaken and misfit strain relaxes. These findings clarify the interplay between mechanical boundary conditions, dimensionality, and polar/antipolar ordering in $CuInP_2Se_6$ thin films and open possibilities for strain engineering of these materials for applications in nanoscale nonvolatile memories, negative capacitance elements, and neuromorphic computing.

[*] corresponding author, e-mail: anna.n.morozovska@gmail.com

[†] corresponding author, e-mail: lqc3@psu.edu

[‡] corresponding author, e-mail: deanevans@zone5tech.com

# I. Introduction

Low-dimensional ferroelectrics, ferrielectrics, and antiferroelectrics attract sustained scientific interest owing to their distinctive polar, piezoelectric, electrocaloric, and pyroelectric responses [1, 2, 3, 4]. Within the broad family of van der Waals (vdW) polar materials, layered $CuInP_2(S,Se)_6$ ferrielectrics are particularly notable [5, 6], as they exhibit tunable ferroelectric, ferrielectric, and antiferroelectric order across bulk crystals, and thin films, as well as freestanding and strained monolayers [7, 8]. Strain engineering and mechanical control of polarization states in layered two-dimensional vdW material $CuInP_2(S,Se)_6$, including monolayers, thin films, and two-dimensional nanoflakes, are of considerable fundamental importance and hold strong promise for nanoscale nonvolatile memory, energy conversion and storage, controllable negative-capacitance elements [9, 10], high-sensitivity photodetection, and X-ray sensing applications [11, 12].

A key feature governing the strain–polarization coupling in ferrielectric $CuInP_2(S,Se)_6$ is the presence of a multi-well potential energy landscape featuring more than two local minima [13, 14, 15], which underpins strain-tunable multiple polar states [9, 16], labyrinthine domains [17] and unconventional “bright” domain walls [18, 19]. Because the depths and positions of these potential wells depend strongly on both temperature and strain, the free-energy profile of uniaxial ferrielectric $CuInP_2(S,Se)_6$ can flatten in the vicinity of nonzero polarization states. Such flattened energy landscapes give rise to anomalous polar and dielectric responses driven by strain – polarization coupling near these states [20, 21, 22]. Recent phase-engineering studies of $CuInP_2(S,Se)_6$ crystals have demonstrated that compositional tuning flattens the free-energy profile and drives transitions across ferroelectric, relaxor, and antiferroelectric states [23]. Analogous to compositional tuning across a morphotropic phase boundary (MPB), epitaxial misfit strain can continuously alter the free energies of competing polar and antipolar states in ferroelectrics, flattening the multi-well potential landscape and lowering the energy barriers between distinct orderings to give rise to intermediate morphotropic regions [24]. However, MPBs remain poorly studied in $CuInP_2(S,Se)_6$.

In bulk crystalline $CuInP_2Se_6$, the spontaneous polarization is oriented normal to the structural layers [18, 19, 25] owing to antiparallel displacements of the $Cu^+$ and $In^{3+}$ cations relative to the midplane of the layers, with a weak in-plane spontaneous polarization also occurring in $CuInP_2S_6$ [26, 27]. In multilayered $CuInP_2Se_6$, $Cu^+$ cation displacements have also been shown to govern ferro-ionic order–disorder transitions and strongly modulate electronic transport [28]. High-pressure and high-temperature experiments on $CuInP_2Se_6$ have further revealed pressure-induced structural and ferroelectric phase transitions accompanied by pronounced dielectric and transport anomalies [29]. Furthermore, combined theoretical and piezoresponse force microscopy (PFM) analyses of $CuInP_2X_6$ $(X = S, Se)$ have established compositional design rules for tuning polarization switching barriers and semiconducting band gaps [30].

In $CuInP_2S_6$ films, the effect of strain on polarization switching is inverted (often termed “anomalous”) compared with many conventional ferroelectric films, in which out-of-plane remanent polarization and coercive fields typically increase markedly under tensile strain and diminish or disappear under compressive strain [16–22]. While strain-induced phenomena in $CuInP_2S_6$ films have been extensively studied, such phenomena in $CuInP_2Se_6$ films remain scarcely explored, with only limited studies reported to date [7, 8]. In particular, the emergence of morphotropic and reentrant states driven by misfit strain and/or finite-size effects in epitaxial $CuInP_2Se_6$ films remains largely unexplored.

To address this knowledge gap, we investigate strain- and size-driven phase transitions, reentrant phases, and morphotropic states emerging in epitaxial $CuInP_2Se_6$ thin films subjected to misfit strain arising from the lattice mismatch between the film and substrate. Our theoretical analysis is formulated within the Landau–Ginzburg–Devonshire (LGD) framework, using material parameters extracted from experimental temperature dependencies of the dielectric permittivity and lattice constants [18, 25, 26] together with first-principles calculations of the antipolar order parameter [7]. The remainder of this paper is organized as follows. **Section II** presents the physical formulation of the problem and the LGD free-energy analysis. **Section III** examines the influence of strain and finite-size effects on the phase diagrams and order parameters of $CuInP_2Se_6$ thin films, while **Section IV** explores how these effects govern the domain structures within the reentrant phases and morphotropic states, and discusses possible applications. **Section V** discusses and summarizes our main findings. Additional details regarding the determination of material parameters, domain-structure calculations, and supplementary figures are provided in the **Supplemental Material** [31].

## II. Landau–Ginzburg–Devonshire free energy of epitaxial $CuInP_2Se_6$ thin films

A schematic of a thin epitaxial $CuInP_2Se_6$ film sandwiched between conductive electrodes and clamped to a rigid substrate is shown in **Fig. 1**. The misfit strain $u_m$ arises due to the lattice mismatch between the film and the substrate [32]. The central part of the figure shows enlarged $CuInP_2Se_6$ layers along with the crystallographic coordinate system. The polar axis $X_3 = "3"$ is normal to the layers, and the $X_1 = "1"$ and $X_2 = "2"$ axes lie in the plane of the layers. For bulk $CuInP_2Se_6$, the symmetry of the high-temperature paraelectric phase is $\bar{3}m$, whereas the symmetry of the low-temperature ferrielectric phase is $3m$. The film thickness is $h$, and the effective thickness of the physical gap or dielectric "dead" layers [33] that may exist at the film surface(s) is $d_{eff}$. Together, these parameters, $u_m$ and $d_{\text{eff}}$, establish the two primary boundary conditions governing the subsequent LGD analysis: (i) mechanical boundary conditions, where clamping to the rigid substrate constrains the in-plane lattice parameters of the film and introduces misfit strain, and (ii) electrical boundary conditions, where physical gaps or dielectric dead layers between the film and electrodes lead to incomplete screening of the spontaneous polarization and generate an internal depolarization field.

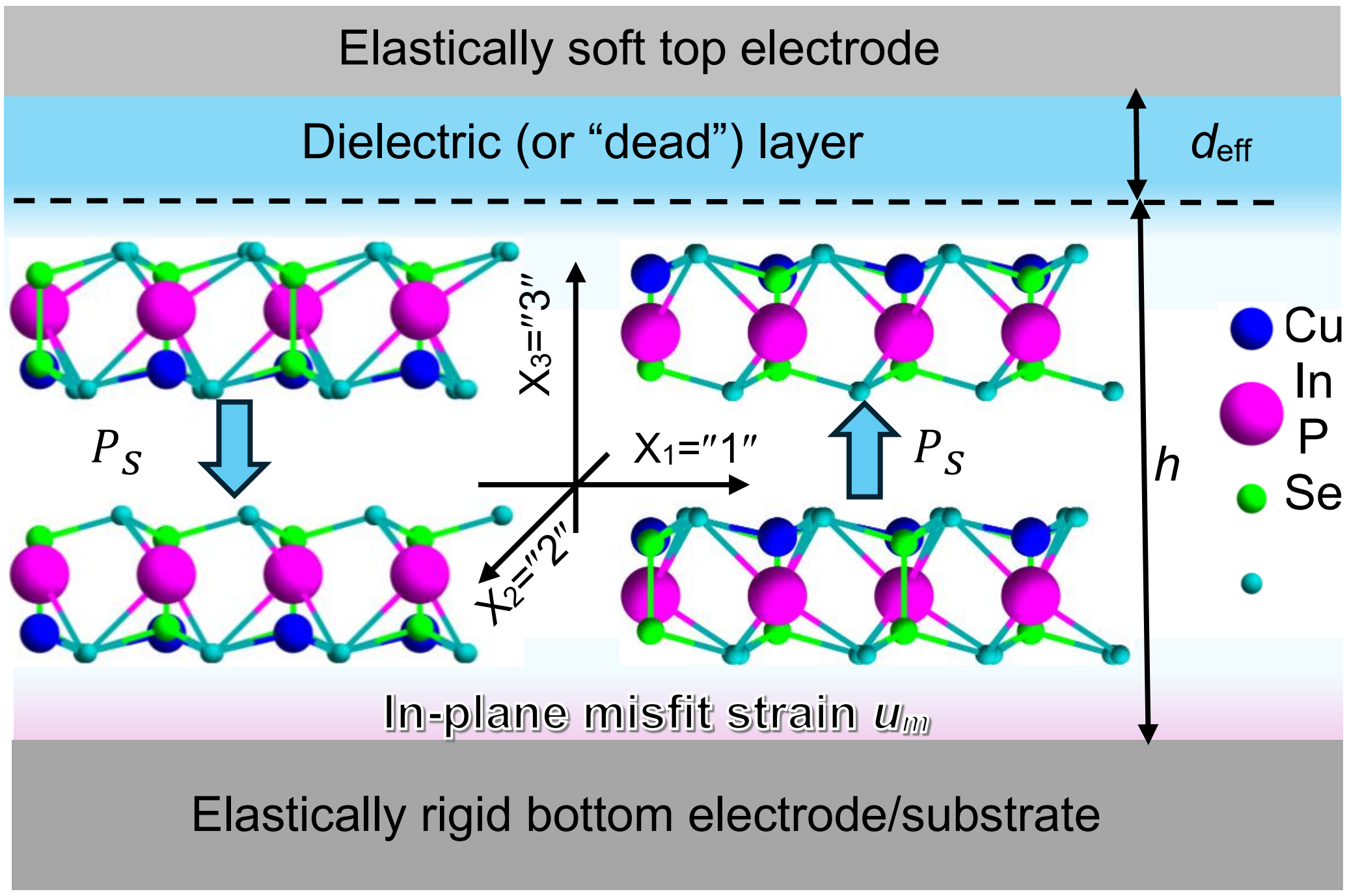

**FIGURE 1.** Schematic of a thin epitaxial $CuInP_2Se_6$ film sandwiched between ideally conducting electrodes and clamped to a rigid substrate. The central inset shows enlarged $CuInP_2Se_6$ layers with the crystallographic coordinate system, where the polar axis $X_3 =$ "3" is normal to the layers and the $X_1 =$ "1" and $X_2 =$ "2" axes lie in the plane of the layers. The direction of spontaneous polarization $\vec{P}_s$ in the layers is indicated by a bold arrow; two domains with opposite polarity are shown.

The ferroelectric (polar) and antiferroelectric (antipolar) order parameters, expressed in terms of the polarizations of the two sublattices, are $\vec{P} = \frac{1}{2}\left(\vec{P}^{(1)} + \vec{P}^{(2)}\right)$ and $\vec{A} = \frac{1}{2}\left(\vec{P}^{(1)} - \vec{P}^{(2)}\right)$, respectively (see Ref. [19] and **Supplemental Material S1** [31]). The full LGD free-energy functional, containing the Landau–Devonshire bulk free energy, the Ginzburg gradient energy, as well as elastic, electrostrictive, and electrostatic contributions, should be minimized subject to the boundary conditions for $\vec{P}$ and $\vec{A}$ at the film surfaces, the elastic boundary conditions, and Poisson's equation with the corresponding boundary conditions for the electric potential (see **Supplemental Material S1** [31]).

In the simplified case of spatially homogeneous one-component order parameters, the Landau–Devonshire bulk free energy density of $CuInP_2Se_6$ depends on $\vec{P}$, $\vec{A}$, and the electric field $\vec{E}$ as follows:

$$G_f = \frac{1}{2}\alpha_{Pf}P^2 + \frac{1}{4}\beta_{Pf}P^4 + \frac{1}{6}\gamma_P P^6 + \frac{1}{2}\alpha_{Af}A^2 + \frac{1}{4}\beta_{Af}A^4 + \frac{1}{6}\gamma_A A^6 + \frac{1}{2}\eta_f P^2A^2 - \vec{P}\vec{E}. \quad (1)$$

Here, $\vec{P} = (0, 0, P)$ and $\vec{A} = (0, 0, A)$. The conditions $\gamma_P > 0$ and $\gamma_A > 0$ ensure the stability of the free-energy functional for arbitrary coefficients $\beta_{Pf}$, $\beta_{Af}$, and $\eta_f$. In the limit $\gamma_P = \gamma_A = 0$, the conditions $\beta_{Pf} > 0$, $\beta_{Af} > 0$, and $\eta_f > -\sqrt{\beta_{Pf}\beta_{Af}}$ must be satisfied for functional stability at the limit of polarization and/or antipolarization tending to infinity. Contributions from the elastic and electrostrictive energies lead to the renormalization of the coefficients $\alpha_{Pf}$ and $\alpha_{Af}$ by the misfit strain and the renormalization of the coefficients $\beta_{Pf}$, $\beta_{Af}$, and $\eta_f$ due to clamping to a rigid substrate [32]. The negative sign in the polarization – electric field interaction term (the last term in Eq. (1)), reflects the lowering of the free energy when the polarization aligns with the electric field.

The coefficients $\alpha_{Pf}$, $\beta_{Pf}$, $\alpha_{Af}$, $\beta_{Af}$, and $\eta_f$ are renormalized by the effective misfit strain $u_m^*$ and the depolarization-field energy as follows [20]:

$$\alpha_{Pf} \approx \begin{cases} \alpha_{PT}(T - T_C) - \frac{4Q_{13}}{s_{11}+s_{12}} u_m^* + \frac{d_{eff}}{\varepsilon_0 \varepsilon_b (h + d_{eff})}, & h \leq h_{cr}, \\ \alpha_{PT}(T - T_C) - \frac{4Q_{13}}{s_{11}+s_{12}} u_m^* + g_{44} \frac{\pi^2}{4h} \left( \frac{4}{\pi\sqrt{\varepsilon_0 \varepsilon_b g_{44}}} - \frac{1}{h} - \frac{1}{d_{eff}} \right), & h > h_{cr}. \end{cases} \tag{2a}$$

$$\alpha_{Af} = \alpha_{AT}(T - T_A) - \frac{4Z_{13}}{s_{11}+s_{12}} u_m^*, \tag{2b}$$

$$\beta_{Pf} = \beta_P + \frac{4Q_{13}^2}{s_{11}+s_{12}} w_d^*, \quad \eta_f = \eta + \frac{4Q_{13}Z_{13}}{s_{11}+s_{12}} w_d^*, \quad \beta_{Af} = \beta_A + \frac{4Z_{13}^2}{s_{11}+s_{12}} w_d^*. \tag{2c}$$

Here, $T_C$ and $T_A$ are the respective Curie temperatures for the ferroelectric and antiferroelectric order parameters, $Q_{ij}$ and $Z_{ij}$ are the electrostrictive and antielectrostrictive strain coefficients, $s_{ij}$ are the components of the elastic compliance tensor, and $g_{44}$ is the component of the polarization gradient tensor. The thickness-dependent effective misfit strain $u_m^*$ and strain-relaxation parameter $w_d^*$ are defined in Eqs. (3) and (4), respectively.

Material parameters $\alpha_{PT}$, $\beta_P$, $\alpha_{AT}$, $\beta_A$, and $\eta$ for bulk $CuInP_2Se_6$, together with the Curie temperatures, electrostrictive coefficients, and elastic constants, were determined from both experimental results [18, 25, 26] and first-principles calculations for the antipolar order parameter [7]. They are listed in **Table S1** of **Supplemental Material S1** [31]. Note that the coefficient $\alpha_{\mathrm{PT}} \sim 4 \times 10^8\ \mathrm{J \cdot m/(C^2 \cdot K)}$ appears anomalously large compared with classical ferroelectrics, for which $\alpha_{\mathrm{T}} \sim 10^5$–$10^7\ \mathrm{J \cdot m/(C^2 \cdot K)}$. This difference determines the metastability of the ferroelectric phase at relatively large $d_{eff}$ ($d_{eff} \gg 1$ nm). The electrostriction coefficient $Q_{13} \approx 0.85$ $\mathrm{m^4/C^2}$ is positive and relatively large, while the antielectrostriction coefficient $Z_{13}$ is assumed negligibly small for $CuInP_2Se_6$. (see **Table S1** of **Supplemental Material** [31]). Negligibly small antielectrostrictive coupling reflects the weak coupling between antipolar sublattice displacements and macroscopic in-plane lattice strain in layered $CuInP_2Se_6$, where local lattice distortions from antiparallel opposite dipole moments largely compensate each other. To verify this assumption, one should consider the dependence of the lattice constants on the antipolar order parameter. To the best of our knowledge, this dependence is not available for $CuInP_2Se_6$.

The second terms in Eqs. (2a) and (2b) originate from the misfit strain. The effective misfit strain $u_m^*$ can be approximated as follows:

$$u_m^* = u_m \left(1 - \exp\left[-\frac{h_d}{h}\right]\right), \tag{3}$$

where $u_m$ is the biaxial misfit strain not affected by dislocation or other strain-relaxation mechanisms, and $h_d$ is the critical thickness for dislocation formation [34]. The relaxation of misfit strain, which occurs in films with thickness $h > h_d$, leads to a decrease in the strain-driven electrostrictive coupling between electric polarization and elastic strain.

The third terms in the two expressions for $h \leq h_{cr}$ and $h > h_{cr}$ in Eq. (2a) originate from the depolarization field $E_{d3}$ inside the $CuInP_2Se_6$ film due to imperfect screening at the film surfaces. Here, $\varepsilon_b$ is the background relative dielectric permittivity [35], and $\varepsilon_0$ is the vacuum permittivity. In the single-domain state, $E_{d3}$ takes the simple analytical form $E_{d3} = -\frac{P_3}{\varepsilon_0 \varepsilon_b} \frac{d_{eff}}{h + d_{eff}}$. The single-domain approximation holds when any surface dielectric layer is ultrathin ($d_{\text{eff}}$ less than 0.1 nm) or absent, such that the depolarization field remains weak and domain formation is energetically unfavorable. For thicker surface dielectric layers, the formation of $c$-type domains can become energetically favorable owing to the associated reduction in the depolarization field [36, 37]. The critical thickness for the onset of a domain structure is given by $h_{cr} = \left(\frac{2}{\pi \sqrt{\varepsilon_0 \varepsilon_b g_{44}}} - \frac{1}{d_{eff}}\right)^{-1}$. Consideration of domain formation requires numerical minimization of the full LGD potential, whereas analytical calculations using a direct variational method yield approximate expressions for $\alpha_{Pf}$ in the so-called shallow polydomain ferroelectric state (the second row in Eq.(2a)). The derivation of the depolarization-field-related terms in Eq.(2a) is presented in **Supplemental Material S2** [31].

The second terms for $\beta_{Pf}$, $\beta_{Af}$, and $\eta_f$ in Eq. (2c) arise from clamping to a rigid substrate. Full relaxation of the clamping-related strain in thick films yields the asymptotic relations $\beta_{Pf} \to \beta_P$, $\eta_f \to \eta$, and $\beta_{Af} \to \beta_A$, since the strain-relaxation parameter $w_d^* \to 0$ for $h \gg h_d$. An approximate analytical expression for $w_d^*$, consistent with this strain relaxation behavior, is:

$$w_d^* \approx 1 - \exp\left[-\frac{h_d}{L}\right], \tag{4}$$

Here, $L$ is the transverse period of spontaneous strain-relaxing ripples determined by the balance between the bending energy of the film and the stretching energy of the underlying substrate or tension field [38]. As a rule, $L$ scales directly with the film thickness $h$ and the elastic compliances mismatch between the film and the substrate. However, more rigorous expressions for $L$ should be obtained in a self-consistent manner. Note that the second terms in Eq. (2c) exist even in the case of an elastically matched substrate ($u_m = 0$) because they are determined by the clamping conditions and not by misfit strain. These terms are absent in free-standing $CuInP_2Se_6$ nanoflakes [21].

The equations of state for spatially homogeneous $P$ and $A$ follow from minimizing the free energy in Eq. (1):

$$\alpha_{Pf} P + \beta_{Pf} P^3 + \gamma_P P^5 + \eta_f P A^2 = E, \tag{5a}$$

$$\alpha_{Af} A + \beta_{Af} A^3 + \gamma_A A^5 + \eta_f P^2 A = 0. \tag{5b}$$

The stability of spatially homogeneous phases and/or states along the extrema given by Eqs. (5) follows from analyzing the inverse susceptibility matrix:

$$\hat{\chi}_{ij}^{-1} = \begin{pmatrix} \frac{\partial^2 G_f}{\partial P^2} & \frac{\partial^2 G_f}{\partial P \, \partial A} \\ \frac{\partial^2 G_f}{\partial P \, \partial A} & \frac{\partial^2 G_f}{\partial A^2} \end{pmatrix} \equiv \begin{pmatrix} \alpha_{Pf} + 3\beta_{Pf} P^2 + 5\gamma_P P^4 + \eta_f A^2 & 2\eta_f P A \\ 2\eta_f P A & \alpha_{Af} + 3\beta_{Af} A^2 + 5\gamma_A A^4 + \eta_f P^2 \end{pmatrix}. \tag{6}$$

The stability conditions that must be satisfied are $\frac{\partial^2 G_f}{\partial P^2} > 0$ and $\frac{\partial^2 G_f}{\partial P^2} \frac{\partial^2 G_f}{\partial A^2} - \left( \frac{\partial^2 G_f}{\partial A \partial P} \right)^2 > 0$, which are equivalent to $\frac{\partial^2 G_f}{\partial P^2} > 0$, $\frac{\partial^2 G_f}{\partial A^2} > 0$, and $\left| \frac{\partial^2 G_f}{\partial A \partial P} \right| < \sqrt{\frac{\partial^2 G_f}{\partial P^2} \frac{\partial^2 G_f}{\partial A^2}}$, take the explicit form:

$$\alpha_{Pf} + 3\beta_{Pf} P^2 + 5\gamma_P P^4 + \eta_f A^2 > 0, \quad \alpha_{Af} + 3\beta_{Af} P^2 + 5\gamma_A P^4 + \eta_f P^2 > 0, \tag{7a}$$

$$\sqrt{\left( \alpha_{Pf} + 3\beta_{Pf} P^2 + 5\gamma_P P^4 + \eta_f A^2 \right) \left( \alpha_{Af} + 3\beta_{Af} A^2 + 5\gamma_A A^4 + \eta_f P^2 \right)} > 2 \left| \eta_f P A \right|. \tag{7b}$$

The free energy $G_f$ allows for "single" paraelectric (PE), antiferroelectric (AFE), ferroelectric (FE), and ferrielectric (FEI) phases in the absence of an external field ($E = 0$). The spontaneous values of the order parameters are $A_s = P_s = 0$ in the PE phase, $A_s \neq 0$ and $P_s = 0$ in the AFE phase, $A_s = 0$ and $P_s \neq 0$ in the FE phase, and $A_s \neq 0$ and $P_s \neq 0$ in the FEI phase. A single-well potential corresponds to the PE phase, two-well potentials correspond to either AFE or FE stable phases, and a four-well potential corresponds to the stable FEI phase, whose typical landscapes in the phase space of the polar ($P$) and antipolar ($A$) order parameters are shown in **Fig. 2(a)–2(d)**. Because of the sixth-order terms in the free energy in Eq. (1), different phases can coexist for specific values of $T$, $u_m$, and $h$, with one phase stable (corresponding to the deepest wells) and the others metastable (corresponding to the shallower wells). A four-well potential corresponds to coexisting FE and AFE phases [**Fig. 2(e)**]. Six-well potentials with nearly flat, merging wells correspond to coexisting FEI+FE and AFE+FEI states [**Figs. 2(f)** and **2(g)**]. An eight-well potential corresponds to the triple FE+AFE+FEI state [**Fig. 2(h)**]. In the coexistence regions, the depths of the potential wells of $G_f$ differ slightly; for example, the $P$ wells are slightly deeper than the $A$ wells in the FE+AFE+FEI state shown in **Fig. 2(h)**. Owing to the specific material constants of $CuInP_2Se_6$, the FEI phase exists only in the low-temperature range (see **Table S3** of **Supplemental Material** [31]), and its free-energy landscape, as well as those of the FEI+FE, AFE+FEI, and FE+AFE+FEI states, resembles a deep trench containing nearly flat and therefore barely distinguishable wells.

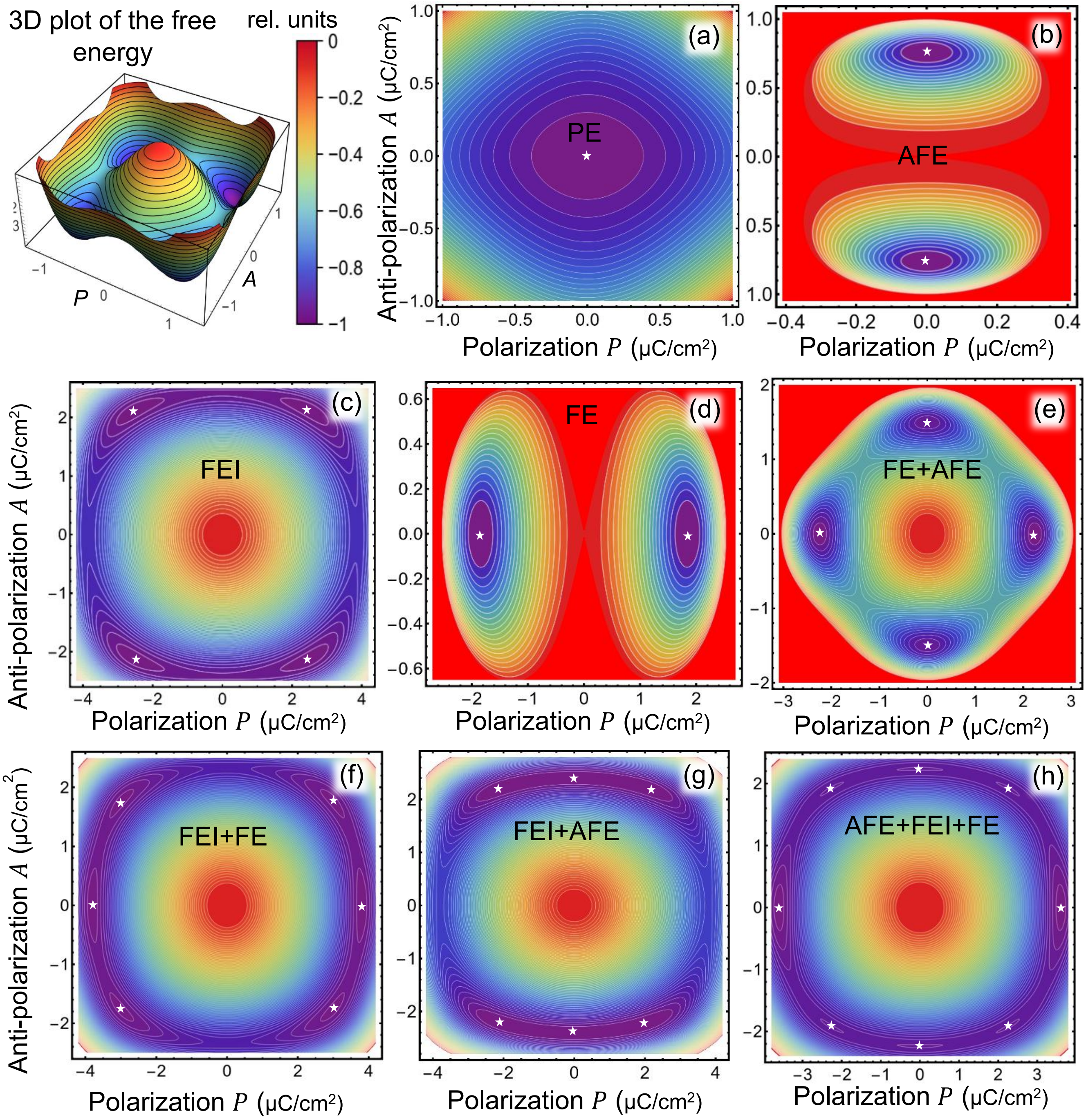

**FIGURE 2.** Typical free-energy landscapes from Eq. (1) in the **(a)** PE, **(b)** AFE, **(c)** FEI, and **(d)** FE individual stable phases, as well as in the coexisting **(e)** FE+AFE, **(f)** FEI+FE, **(g)** FEI+AFE, and **(h)** FE+AFE+FEI states, plotted in the phase space of the polar ($P$) and antipolar ($A$) order parameters. The color scale for the contour maps **(a)–(h)** is shown in relative units, where red corresponds to the highest energy and violet to the energy minimum. Small white asterisks mark the positions of the energy minima in the contour maps **(a)–(h)**. The top-left panel shows a typical 3D plot of the free energy, where four global minima are separated by low-energy saddle points (passes) surrounding a central maximum at the origin. Material parameters for bulk

$CuInP_2Se_6$ are listed in **Table S1** of **Supplemental Material** [31]. Calculations are performed for a $CuInP_2Se_6$ film thickness $h = 25$ nm and $d_{eff} = 0$; the corresponding temperatures $T$ and misfit strain $u_m$ are listed in **Table S3** of **Supplemental Material** [31].

The evolution of the free-energy landscapes shown in **Fig. 2** is governed by temperature $T$ and misfit strain $u_m$, since these parameters determine the signs and magnitudes of the polar stiffness $\alpha_{Pf}$ and antipolar stiffness $\alpha_{Af}$ at fixed $d_{\text{eff}}$ [see Eq. (2)]. Because the electrostriction coefficient $Q_{13}$ is positive and the electrostriction coefficient $Z_{13}$ is assumed negligibly small for $CuInP_2Se_6$, tensile strain ($u_m > 0$) lowers $\alpha_{Pf}$ and enhances $P_s$, which in turn increases the effective antipolar stiffness $(\alpha_{Af} + \eta_f P_s^2)$ and suppresses $A_s$, whereas compressive strain ($u_m < 0$) favors $A_s$ and suppresses $P_s$ at fixed $T$ and $d_{\text{eff}}$. The relative depths of the $A$- and $P$-potential wells become comparable and the energy barriers separating them become low in the FEI + FE and FEI + AFE states, and especially in the triple FE + AFE + FEI state. Importantly, strained $CuInP_2Se_6$ films can exhibit morphotropic properties in the FE + AFE + FEI state, as will be shown in the following sections.

The stability and metastability regions of the different phases and their possible coexistence can be tuned by the temperature $T$, effective misfit strain $u_m$, film thickness $h$, and screening conditions determined by $d_{\text{eff}}$. Approaches to controlling the phase diagrams and the formation of morphotropic regions in strained $CuInP_2Se_6$ films by varying $T$, $u_m$, and $h$ are analyzed in in **Section III**.

The flat-well potential landscape inherent to the morphotropic FE+AFE+FEI state can enable quasi-continuous electric switching of the spontaneous polarization among the manifold-degenerate metastable states within a deep trench, in contrast to the binary switching (between "up" and "down" states) typical of uniaxial ferroelectrics. Strong $P$–$A$ coupling doubles the number of quasi-continuous, manifold-degenerate metastable states of the order parameters, thereby opening prospects for applying strained $CuInP_2Se_6$ films in advanced nonvolatile memories, negative-capacitance elements [9, 10], and neuromorphic computing [4]. The prospects for quasi-continuous electric switching involving curled polarization and antipolarization states within the morphotropic region will be explored in **Section IV**.

## III. Strain- and size-induced effects on phase diagrams and order parameters of $CuInP_2Se_6$ thin films

Calculations of the phase diagrams and order parameters were performed in Mathematica 15.0 [39] using the built-in NSolve function to obtain all numerical roots of the high-degree algebraic equations corresponding to the globally stable and metastable free-energy states from Eq. (1). All calculations were carried out in the absence of an external field. Note that closed-form analytical expressions for the phase stability conditions are unavailable for the 2-4-6-order LGD free energy in Eq. (1).

Phase diagrams showing stable and metastable phases, together with the magnitudes of the polar and antipolar order parameters as functions of temperature $T$ and misfit strain $u_m$, are shown in **Fig. 3**. The plots were calculated for an epitaxial $CuInP_2Se_6$ film of fixed thickness $h = 25$ nm. The film is either covered with perfectly conducting electrodes ($d_{eff} = 0$, **Fig. 3(a)**) or separated from the electrodes by an effective dielectric layer of thickness $d_{eff} = 1$ nm [**Figs. 3(b)–3(d)**]. Because the critical thickness for dislocation formation, $h_d = 100$ nm, is much larger than the film thickness – such that $\exp(-h_d/h) \ll 1$ in Eq. (6) – dislocations do not affect the phase diagrams shown in **Fig. 3**.

Because of perfect screening of the polarization-induced surface charges by the conducting electrodes being in the close contact with ferroelectric ($d_{eff} = 0$), the depolarization field vanishes and thus there is no associated energy to be reduced through polar domain formation. Consequently, stable or metastable ferroelectric states are single-domain (SDFE) in **Fig 3(a)**. Regions of coexisting stable and metastable phases in **Fig. 3(a)** are denoted as SDFE + AFE, AFE + SDFE, FEI + SDFE, and SDFE + FEI, where the first listed phase is globally stable and the second listed phase is metastable within the corresponding region. The PE phase is stable at temperatures above $T_A \approx 222$ K, and its boundary with the AFE phase is misfit-independent owing to the assumption of a negligibly small antielectrostrictive coupling ($Z_{13} \approx 0$). By contrast, the PE–SDFE boundary depends on misfit strain, and the corresponding transition temperature increases with increasing $u_m$ due to the positive electrostrictive coupling ($Q_{13} > 0$) between polarization and misfit strain [see Eq. (2a) and **Table S1** of **Supplemental Material** [31]. Because of this positive electrostrictive coupling, the SDFE phase becomes stable at or above room temperature for large tensile misfit strain ($u_m$ greater than $4\%$), whereas the AFE phase is stable for large compressive misfit strain ($u_m$ less than $-4\%$). Indeed, the coefficient $\alpha_{Pf}$, whose negative sign is required for stability of the FE phase, becomes negative for $T < T_C + \frac{4Q_{13}u_m^*}{\alpha_{PT}(s_{11}+s_{12})}$ and increases in magnitude with increasing $u_m$ for $Q_{13}u_m^* > 0$ [see Eq. (2a)].

The triangular region of FEI phase stability and metastability, comprising the FEI phase as well as coexisting FEI + SDFE and SDFE + FEI states, lies at low temperatures (below 60 K), with its lower base corresponding to misfit strain between $-3.2\%$ and $0.5\%$ at $T = 0$ K. A relatively large, quasi-elliptical region divided into two parts by a slightly curved boundary corresponds to reentrant AFE + SDFE states [left part of **Fig. 3(a)**] and reentrant SDFE + AFE states [right part of **Fig. 3(a)**]. This region, composed of two subregions, occupies the central part of the diagram, spanning temperatures between 20 K and $T_A$ and misfit strain between $-4\%$ and $3\%$. A narrow region of coexisting FE, FEI, and AFE phases, designated as "TP," separates the regions of coexisting FEI +

SDFE, SDFE + FEI, AFE + SDFE, and SDFE + AFE states. Therefore, the domains of different types (involving FE, FEI, and AFE) may be expected in this region of phase diagram; however, incomplete screening is required for domain formation to occur.

Under conditions of incomplete screening ($d_{\text{eff}} = 1$ nm), a nonzero depolarization field exists that opposes the spontaneous polarization. The formation of polar domains lowers the depolarization-field energy and becomes energetically favorable when $h/d_{\text{eff}}$ is less than $10^3$. Consequently, stable and metastable ferroelectric states are polydomain ferroelectric (PDFE) states, as shown in **Fig. 3(b)**. The black dashed line in **Fig. 3(b)** marks the boundary between the PDFE and PE phases, which was obtained analytically from Eq. (S.11) derived in **Supplemental Material S2** [31]. Regions of coexisting stable and metastable phases in **Fig. 3(b)** are denoted as PDFE + AFE, AFE + PDFE, FEI + PDFE, and PDFE + FEI, where for each region the first listed phase is globally stable and the second listed phase is metastable within the corresponding region. The label "MP" denotes the narrow morphotropic region of coexisting PDFE, FEI, and AFE phases, where exceptional polar and electromechanical properties are expected. The unusual domain structures that may emerge in this region are discussed in the next section. The topology of the phase diagram in **Fig. 3(b)** closely resembles that in **Fig. 3(a)**, except for the replacements SDFE $\rightarrow$ PDFE and TP $\rightarrow$ MP. A minor difference between the diagrams calculated for $d_{eff} = 0$ and $d_{eff} = 1$ nm lies in the position of the PE–FE boundary, which shifts by about 5 K to slightly lower temperatures [compare **Figs. 3(a)** and **3(b)**], because the depolarization fields present for $d_{eff} = 1$ nm suppress polar order and the resulting domain structures cannot screen the depolarization field completely. Note that the difference between the diagrams calculated for $d_{\text{eff}} = 0$ and $d_{\text{eff}} > 0$ grows with increasing $d_{\text{eff}}$ and/or $h$ (see **Fig. S3.1** of **Supplemental Material S3** [31] for details).

The maximum value of the polar order parameter – namely, the spontaneous polarization $P_s$ in the central region of polar domains – is shown in **Fig. 3(c)**. as a function of temperature $T$ and misfit strain $u_m$. The magnitude of $P_s$ is largest in the stable PDFE phase at tensile strain above 3% and low temperatures; it becomes significantly smaller in the metastable PDFE phase at compressive strain below $-2.5\%$ and temperatures above 150 K (i.e., in the upper part of the region bounded by the white dotted curves), as well as in the stable FEI phase for $u_m$ less than $-2.5\%$. The spontaneous polarization vanishes continuously at the PE–PDFE boundary because this boundary corresponds to a second-order phase transition. Globally stable values of $P_s$ are shown in **Fig. S3.4(c)** of **Supplemental Material S3** [31].

**Figure 3(d)** shows the spontaneous antipolar order parameter $A_s$ as a function of temperature $T$ and misfit strain $u_m$. The magnitude of $A_s$ is largest in the stable AFE phase at compressive strain below $-2.5\%$ and at low temperatures; it becomes significantly smaller in the PDFE + AFE state (where the AFE phase is metastable) at temperatures above 200 K (i.e., in the upper part of the region bounded by the white dotted curves), and slightly smaller in the stable FEI phase. The value of $A_s$ vanishes continuously at the PE–AFE boundary because this boundary corresponds to a second-order phase transition. Globally stable values of $A_s$ are shown in **Fig. S3.4(d)** of **Supplemental Material S3** [31]. Although $P_s$ and $A_s$ have the same units, $P_s$ represents the net spontaneous polarization, whereas $A_s$ characterizes the magnitude of antipolar ordering, which can be nonzero when the net polarization is absent.

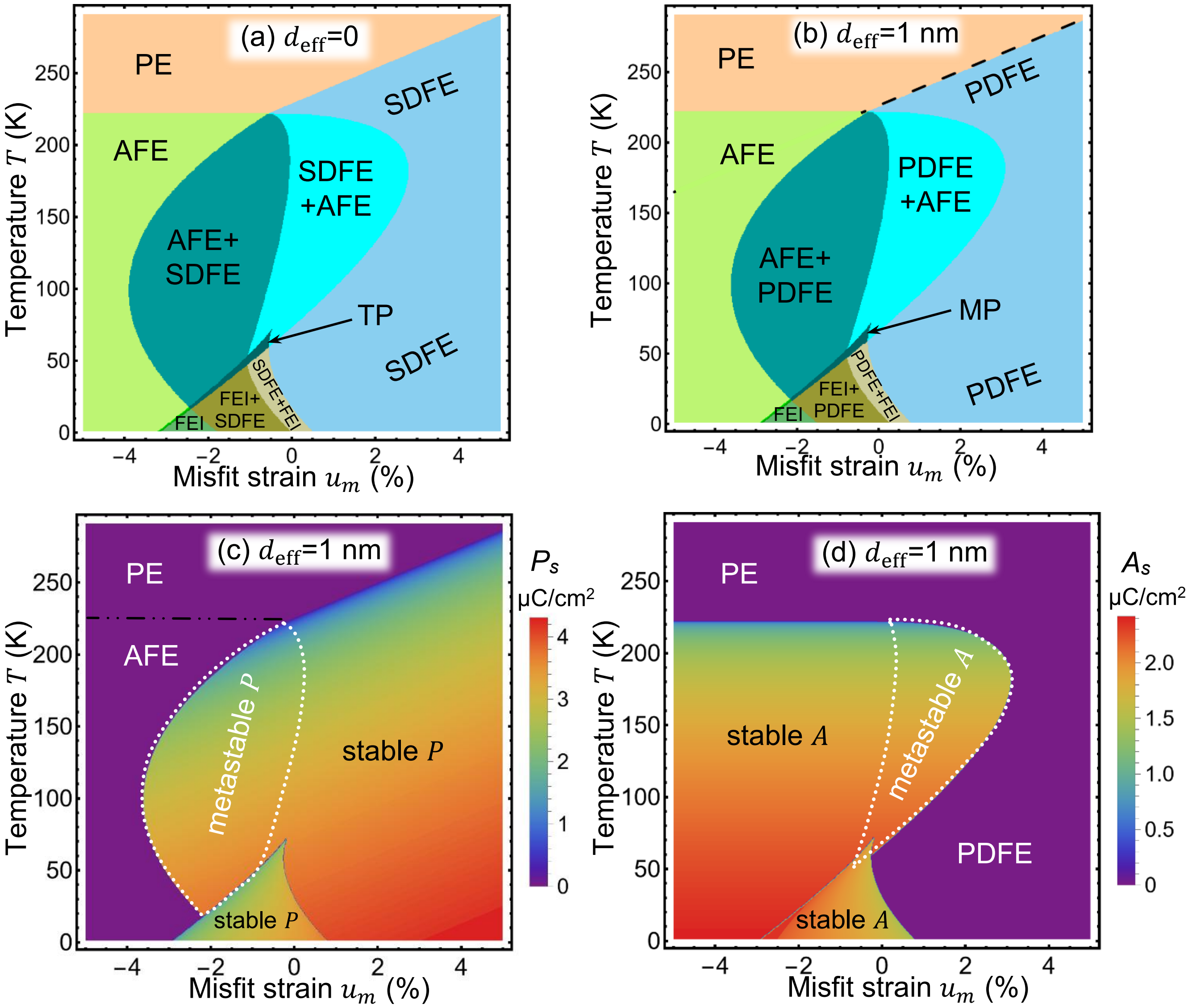

**FIGURE 3.** Phase diagrams showing stable and metastable phases under conditions of perfect **(a)** and imperfect **(b)** screening, and magnitudes of the polar (spontaneous polarization $P_s$) **(c)** and antipolar (spontaneous antipolarization $A_s$) (**d**) order parameter as functions of absolute temperature $T$ and misfit strain $u_m$. Plots are calculated for a $CuInP_2Se_6$ film of thickness $h = 25$ nm covered with perfectly conducting electrodes [$d_{\text{eff}} = 0$, part **(a)**] or with an effective dielectric layer of thickness $d_{\text{eff}} = 1$ nm [parts **(b)–(d)**]. The black dashed line in part **(b)** marks the boundary between the PDFE and PE phases. Coexistence regions of stable and metastable phases in parts **(a)** and **(b)** are denoted as SDFE + AFE (or PDFE + AFE), AFE + SDFE

(or AFE + PDFE), FEI + SDFE (or FEI + PDFE), and SDFE + FEI (or PDFE + FEI), where the first listed phase is globally stable and the second listed phase is metastable within the corresponding region. The label "TP" denotes the region of coexisting SDFE, FEI, and AFE phases. The label "MP" denotes the morphotropic region of coexisting PDFE, FEI, and AFE phases. The plotted order parameters correspond to metastable phases in the regions bounded by the white dotted curves. Material parameters of bulk $CuInP_2Se_6$ are listed in **Table S1** [31]; the critical thickness for dislocation formation is $h_d = 100$ nm.

In summary, **Fig. 3** illustrates strain-induced phase transitions in epitaxial $CuInP_2Se_6$ thin films: antipolar ordering prevails at large compressive misfit strain, whereas polar ordering dominates at large tensile misfit strain above $3\%$. Ferrielectric states with simultaneous polar and antipolar orderings, as well as reentrant AFE + PDFE and morphotropic AFE + FEI + FE states, can emerge at small and intermediate misfit strain between $-3\%$ and $3\%$, and relatively low temperatures (below 50 – 70 K). The physics governing morphotropic stability is captured by Eqs. (2a) and (2b) over the strain–temperature regime where $\alpha_{Pf} \cong \alpha_{Af} < 0$. Strong repulsive biquadratic coupling ($\eta_f > 0$) and relatively large positive electrostrictive coupling ($Q_{13} > 0$) induce direct competition between $P_s$ and $A_s$: tensile strain reduces polar stiffness $\alpha_{Pf}$ and promotes $P_s$, raising the effective antipolar stiffness $\alpha_{Af} + \eta_f P_s^2$ and suppressing $A_s$, whereas compressive strain favors $A_s$ at the expense of $P_s$.

Having examined the effects of misfit strain on phase stability, we now consider the effects of film thickness. Phase diagrams of stable and metastable phases, together with the magnitudes of the polar and antipolar order parameters as functions of temperature $T$ and film thickness $h$, are shown in **Fig. 4**. The plots are calculated for epitaxial $CuInP_2Se_6$ films subjected to an intermediate compressive misfit strain ($u_m = -0.75\%$) that favors coexisting polar and antipolar orderings and intersects both TP and MP regions in **Fig. 3**. The $CuInP_2Se_6$ films are either covered with perfectly conducting electrodes [$d_{\text{eff}} = 0$, **Fig. 4(a)**] or separated from the electrode by an effective dielectric layer of thickness $d_{\text{eff}} = 1$ nm [**Figs. 4(b)–4(d)**]. All designations of stable and metastable phases are the same as in **Fig. 3**.

Because the depolarization field vanishes and polar domain formation does not occur at $d_{\text{eff}} = 0$, all size effects shown in **Fig. 4(a)** arise from dislocation formation, whose contribution becomes noticeable for $h$ greater than $h_d/3$ because $\exp(-h_d/h)$ reduces the effective misfit strain according to Eq. (6) ($h_d/3 \approx 33$ nm for $h_d = 100$ nm). For $h$ less than $h_d/3$, the phase diagram consists of horizontal stripes of the PE, AFE, AFE + SDFE, SDFE + AFE, TP, SDFE + FEI, and FEI + SDFE states, which are $h$-independent owing to the absence of depolarization effects and the negligibly small dislocation contribution. Note that incomplete screening is required for polar domain stability in the TP state. Near $h \approx h_d$, the misfit strain contribution decreases strongly, and the thin stripe of the AFE phase disappears, being replaced by the SDFE and/or SDFE + AFE states that coexist because $T_C \approx T_A$ (see **Table S1** of **Supplemental Material S1** [31], with $T_C \approx 229$ K and $T_A \approx 222$ K). The boundary between the PE phase and the SDFE + AFE state, which exists for $h$ less than $h_d/3$, is nearly thickness-independent. The PE–SDFE boundary emerging for $h \geq h_d$ is weakly thickness-dependent, and the corresponding transition temperature $T_{\text{PE–FE}}$, given by $T_{\text{PE–FE}} = T_C + \frac{4Q_{13}u_m^*}{\alpha_{PT}(s_{11}+s_{12})}$, increases weakly with increasing thickness because of the positive electrostrictive coupling ($Q_{13} > 0$). For $h \geq h_d$, the stability region of the SDFE + AFE state expands, the TP state disappears, a low-temperature SDFE state emerges, and the area of the low-temperature FEI + SDFE region decreases strongly with increasing $h$. Note that the coexisting AFE + SDFE states are reentrant for $h \geq h_d$.

Because polar domain formation becomes energetically favorable at $d_{\text{eff}} = 1$ nm and $\frac{h}{d_{\text{eff}}}$ less than $10^3$, stable or metastable ferroelectric states are polydomain (PDFE) in **Fig. 4(b)**. The black dashed line in **Fig. 4(b)** marks the boundary between the PDFE and PE phases, which was obtained analytically from Eq. (S.11) derived in **Supplemental Material S2** [31]. The structure of the phase diagram in **Fig. 4(b)** calculated for $d_{\text{eff}} = 1$ nm is qualitatively similar to that in **Fig. 4(a)** calculated for $d_{\text{eff}} = 0$. However, apart from the replacements SDFE → PDFE and TP → MP, there are also significant quantitative differences caused by the depolarization field present at $d_{\text{eff}} = 1$ nm. The main difference between the diagrams lies in the position of the stable AFE — metastable PDFE boundary, which shifts to significantly lower temperatures at $d_{\text{eff}} = 1$ nm, because the depolarization field suppresses polar order [compare the areas of the AFE regions in **Figs. 4(b)** and **4(b)**]. At lower temperatures, the depolarization field renders polar order metastable and thereby enhances the stability of the AFE and FEI phases, which increases the areas of the AFE + PDFE and FEI + PDFE regions. A relatively narrow MP region of coexisting PDFE, FEI, and AFE phases separates the AFE + PDFE and FEI + PDFE states for $h$ less than $h_d$, or the PDFE + AFE and PDFE + FEI states for $h$ greater than $h_d$ [see **Fig. 4(b)**], because the misfit strain contribution decreases for $h$ greater than $h_d$ and nearly vanishes for $h/h_d$ greater than 3. The coexisting AFE + PDFE states are reentrant for $h \geq h_d$. Because the depolarization-field energy, which also decreases with increasing film thickness, becomes negligible at much larger thicknesses ($h$ greater than $10^3 d_{\text{eff}}$), unusual domain structures may be expected in the MP region. This possibility is discussed in the next section. The difference between the diagrams calculated for $d_{\text{eff}} = 0$ and $d_{\text{eff}} > 0$ grows strongly with increasing $d_{\text{eff}}$ (see **Fig. S3.2** of **Supplemental Material S3** [31] for details).

**Figure 4(c)** shows the maximal spontaneous polarization $P_s$ as a function of temperature $T$ and film thickness $h$. The magnitude of $P_s$ is largest in the stable PDFE state at thicknesses above 100 nm and low temperatures; it becomes significantly smaller in the metastable PDFE states at temperatures above 150 K (i.e., in the upper part of the region bounded by the white dotted curves), as well as in the MP state at temperatures below $50$ K. The magnitude of $P_s$ is relatively large in the stable FEI phase and in the coexisting FEI + PDFE states. The spontaneous polarization vanishes continuously at the AFE–PDFE and PE–PDFE boundaries because these boundaries correspond to second-order phase transitions. Globally stable values of $P_s$ are shown in **Fig. S3.5(c)** of **Supplemental Material S3** [31].

**Figure 4(d)** shows the spontaneous antipolar order parameter $A_s$ as a function of temperature $T$ and film thickness $h$. The magnitude of $A_s$ is largest in the AFE + PDFE state at temperatures below $100$ K (where the AFE phase is stable); it becomes slightly smaller in the PDFE + FEI state and significantly smaller in the PDFE + AFE state (where the AFE phase is metastable) at temperatures above $200$ K (i.e., in the upper triangular part of the region bounded by the white dotted curves). The value of $A_s$ vanishes continuously at the PE–AFE boundary because this boundary corresponds to a second-order phase transition. Globally stable values of $A_s$ are shown in **Fig. S3.5(d)** of **Supplemental Material S3** [31].

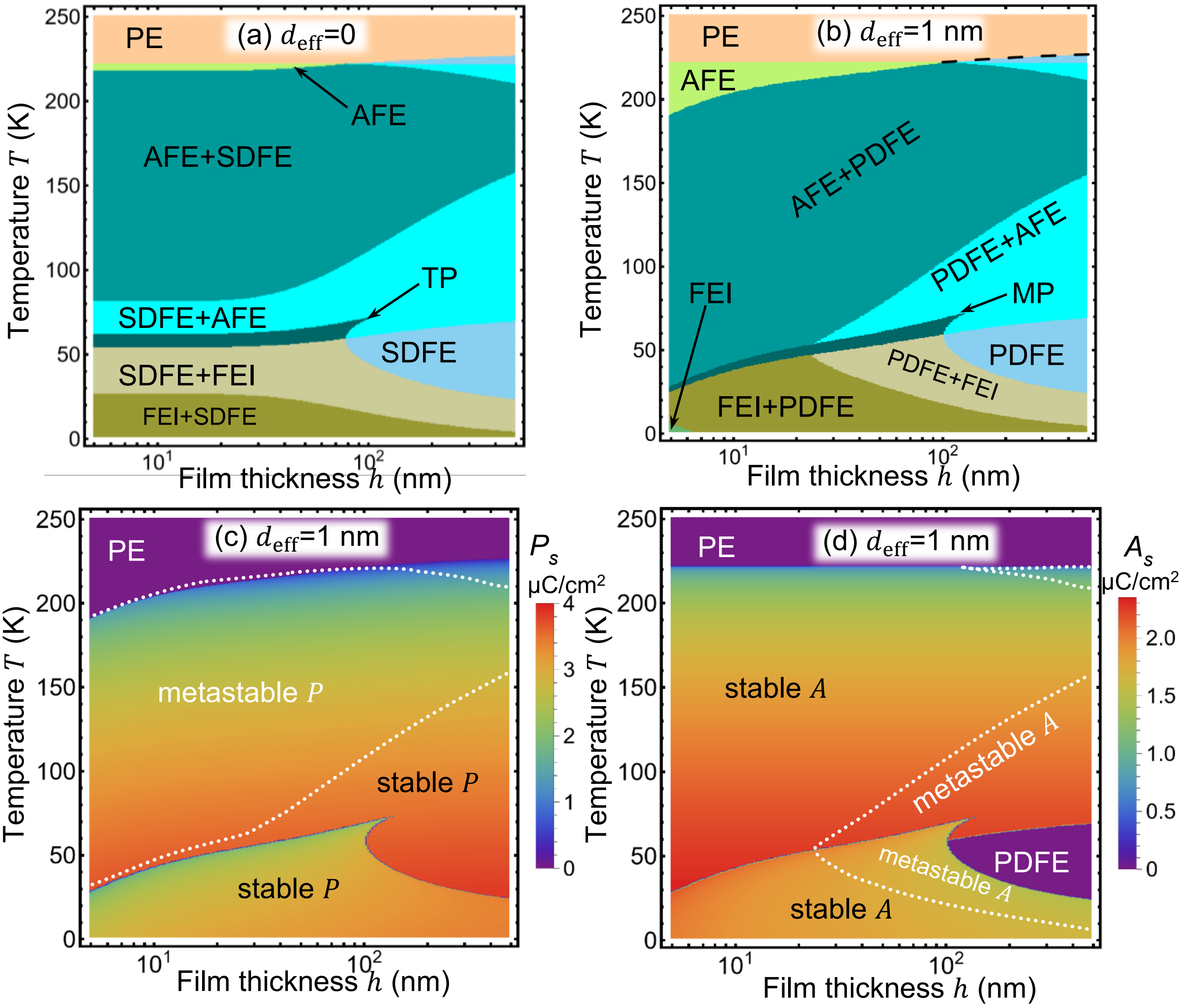

**FIGURE 4.** Phase diagrams showing stable and metastable phases under conditions of perfect **(a)** and imperfect **(b)** screening, and magnitudes of the polar (spontaneous polarization $P_s$) **(c)** and antipolar (spontaneous antipolarization $A_s$) (**d**) as functions of film thickness $h$ and absolute temperature $T$. The plotted order parameters correspond to metastable phases in the regions bounded by the white dotted curves. Plots are calculated for a $CuInP_2Se_6$ film subjected to a misfit strain $u_m = -0.75\%$ and covered with perfectly conducting electrodes [$d_{\text{eff}} = 0$, part **(a)**] or with an effective dead layer of thickness $d_{\text{eff}} = 1$ nm [parts **(b)–(d)**]. Phase designations and other material parameters are the same as in **Fig. 3**.

In summary, **Fig. 4** illustrates the possibilities for size-driven phase transitions in $CuInP_2Se_6$ thin films subjected to compressive misfit strain. States with stable antipolar ordering prevail at small thicknesses ($h$ much less than $h_d$ and $h$ much less than $10^3 d_{\text{eff}}$) owing to the strong influence of depolarization fields, which suppress polar order for $h$ much less than $10^3 d_{\text{eff}}$, and compressive misfit strain, which remains unrelaxed for $h$ much less than $h_d$. States with stable polar ordering dominate in thicker films for $h \geq 10^2 d_{\text{eff}}$ and $h \geq h_d$, because the depolarization field weakens and misfit strain relaxation becomes significant with increasing film thickness.

Phase diagrams showing stable and metastable phases, together with the magnitudes of the polar and antipolar order parameters as functions of misfit strain $u_m$ and film thickness $h$, are shown in **Fig. 5**. The plots are calculated at a temperature $T = 150$ K that is low enough to stabilize coexisting polar and antipolar orderings. The $CuInP_2Se_6$ films are either covered with perfectly conducting electrodes [$d_{\text{eff}} = 0$, **Fig. 5(a)**] or separated from the electrode by an effective dead layer of thickness $d_{\text{eff}} = 1$ nm [**Figs. 5(b)–5(d)**]. Phase designations and other material parameters are the same as in **Fig. 3**.

Because the depolarization field vanishes and polar domains does not occur at $d_{\text{eff}} = 0$, all size effects shown in **Fig. 5(a)** arise from dislocation formation, whose contribution becomes noticeable for $h$ greater than $h_d/3$. Owing to the absence of a depolarization field, the boundaries between different phases and/or states are $h$-independent for $h$ less than $h_d/3$. For $h$ less than $h_d/3$, the AFE phase is stable at large compressive strain ($u_m$ less than $-3.6\%$), the AFE + SDFE state exists for $u_m$ between $-3.6\%$ and $-0.25\%$, the SDFE + AFE state exists for $u_m$ between $-0.25\%$ and $2.5\%$, and the SDFE phase is stable at large tensile strain ($u_m$ greater than $2.5\%$).

The structure of the phase diagram calculated for $d_{\text{eff}} = 1$ nm is similar to that of the diagram calculated for $d_{\text{eff}} = 0$ [compare **Fig. 5(b)** and **Fig. 5(a)**]. However, apart from the replacement SDFE $\rightarrow$ PDFE, there are quantitative differences caused by the contributions of the depolarization field and domain-wall energies, which are significant at $d_{\text{eff}} = 1$ nm. The depolarization-field contribution produces $h$-dependent curved boundaries between the AFE and AFE + PDFE phases, as well as between the PDFE + AFE and PDFE phases, which shift toward larger misfit strain in **Fig. 5(a)**. Because the depolarization field suppresses polar order, the areas of the stable AFE phase and the AFE + PDFE state increase with increasing $d_{\text{eff}}$, whereas the areas of the PDFE phase and the PDFE + AFE state decrease with increasing $d_{\text{eff}}$ [compare **Fig. 5(b)** and **Fig. S3.2** of **Supplemental Material S3** [31]].

**Figure 5(c)** shows the maximal spontaneous polarization $P_s$ as a function of misfit strain $u_m$ and film thickness $h$. The magnitude of $P_s$ is largest in the stable PDFE phase; it becomes slightly smaller in the PDFE + AFE state and significantly smaller in the AFE + PDFE state, where the PDFE phase is metastable (i.e., in the region bounded by the white dotted curves). The spontaneous polarization disappears in the stable AFE phase; and the boundary between the AFE phase and the AFE+PDFE state corresponds to a first-order phase transition. Globally stable values of $P_s$ are shown in **Fig. S3.6(c)** of **Supplemental Material S3** [31].

**Figure 5(d)** shows the spontaneous antipolar order parameter $A_s$ as a function of misfit strain $u_m$ and film thickness $h$. The magnitude of $A_s$ is about $2\ \mu\text{C/cm}^2$ in the stable AFE phase, in the AFE + PDFE state, and in the PDFE + AFE state, where antipolar order is metastable. In all these states, $A_s$ is nearly independent of strain and thickness because the temperature is low enough ($T = 150$ K) and depolarization effects do not affect antipolar order. Spontaneous antipolar order disappears in the stable PDFE phase, and the boundary between the PDFE phase and the PDFE + AFE state corresponds to a first-order phase transition. Globally stable values of $A_s$ are shown in **Fig. S3.6(d)** of **Supplemental Material S3** [31].

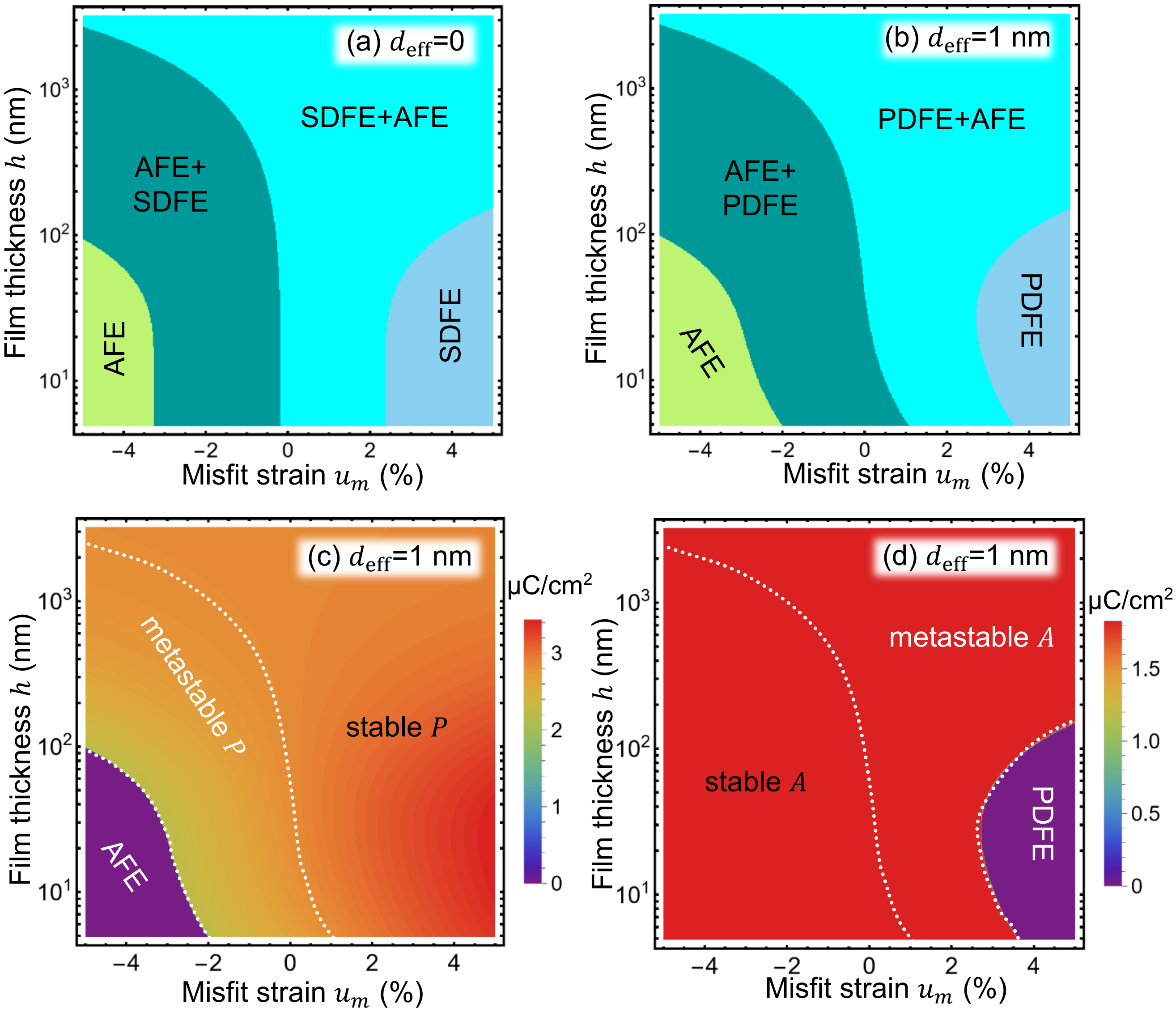

**FIGURE 5.** Phase diagrams showing stable and metastable phases under conditions of perfect **(a)** and imperfect **(b)** screening, and magnitudes of the polar (spontaneous polarization $P_s$) **(c)** and antipolar (spontaneous antipolarization $A_s$) **(d)** as a function of thickness $h$ and misfit strain $u_m$. The plotted order parameters correspond to metastable phases in the regions bounded by the white dotted curves. Plots are calculated for the $CuInP_2Se_6$ film covered with perfectly conducting electrodes ($d_{\text{eff}} = 0$, part **(a)**), or with the effective dielectric layer of thickness $d_{\text{eff}} = 1$ nm (parts **(b, c, d)**); the absolute temperature $T = 150$ K for all plots. Phase designations and other material parameters are the same as in **Fig. 3**.

In summary, **Fig. 5** illustrates the possibilities for strain- and thickness-induced phase transitions in epitaxial $CuInP_2Se_6$ thin films at relatively low temperatures ($T = 150$ K): antipolar ordering prevails at large compressive misfit strain ($u_m < -3\%$) and small film thicknesses ($h < h_d$), whereas polar ordering dominates at large tensile misfit strain ($u_m > 3\%$), or in thick films ($h \gg h_d$) where strain relaxation and weakening of the depolarization field stabilize the ferroelectric phase. Coexisting polar–antipolar states (AFE + PDFE and PDFE + AFE) emerge across intermediate misfit strain and thicknesses, with their stability regions strongly governed by the interplay between misfit strain relaxation and incomplete screening.

## IV. Influence of strain-induced effects on domain structure in $CuInP_2Se_6$ thin films

Calculations of the relaxed spatial distributions of the order parameters $P(\vec{x})$ and $A(\vec{x})$ were performed in Mathematica 15.0 [39] using the built-in finite-element modeling (FEM) module to solve the time-dependent LGD equations coupled with the elastic and electrostatic equations (see **Supplemental Material S2** [31] for details). Natural boundary conditions were imposed on the order parameters, namely $\left.\frac{\partial P}{\partial x_3}\right|_{x_3=0,h} = 0$ and $\left.\frac{\partial A}{\partial x_3}\right|_{x_3=0,h} = 0$. The elastic boundary conditions correspond to a fixed in-plane misfit strain at the bottom surface ($u_{11}|_{x_3=0} = u_{22}|_{x_3=0} = u_m$) and a mechanically free top surface. The electric boundary conditions correspond to a grounded bottom electrode at $x_3 = 0$ and an effective dielectric gap of thickness $d_{\text{eff}}$ between the upper surface of the film at $x_3 = h$ and the top electrode at $x_3 = h + d_{\text{eff}}$. The initial distributions of $P(\vec{x})$ and $A(\vec{x})$ were taken as small random fluctuations of $P$ and $A$, or a superposition of periodic $P$-domain stripes and small random fluctuations of $P$ and $A$.

**Figure 6** illustrates typical changes in the domain structure emerging near an electrically open surface ($d_{\text{eff}} \gg 1$ nm) of a $CuInP_2Se_6$ film with decreasing tensile misfit strain $u_m$ (from 3.0% to 0.5%) and temperature $T$ (from 235 K to 30 K). The initial distributions of $P(\vec{x})$ and $A(\vec{x})$ were taken as a superposition of periodic $P$-domain stripes and small random fluctuations.

A “shallow” PDFE state, characterized by low-contrast $P$-domain stripes separated by wide domain walls, is stable at large tensile misfit strain ($u_m \geq 1.5\ \%$) and temperatures above $T_A$ but slightly below $T_{\text{PDFE}}$ (see **Figs. 6(a)** and **6(b)**). An approximate analytical expression for $T_{\text{PDFE}}$ is given by Eq. (S11) in **Supplemental Material S2** [31]. The domain walls broaden as they approach the top surface, and the $P$-domains vanish near the surface to reduce the depolarization-field energy.

A reentrant PDFE+AFE state, characterized by higher-contrast $P$-domain stripes separated by thinner domain walls and a large antipolar-order magnitude near the top surface, can be stable at temperatures below $T_A$ and tensile misfit strain in the range $1.5\% \leq u_m \leq 4.5\%$ (see **Figs. 6(c)** and **6(d)**). The region of antipolar-order stability expands from the top surface along the $P$-walls with a further decrease in temperature and misfit strain (compare **Figs. 6(d)**, **6(f)** and **6(h)**). The antipolar order becomes stable due to the $\text{stable PDFE} + \text{metastable AFE} \rightarrow \text{stable AFE} + \text{metastable PDFE}$ transition that occurs with a decrease in tensile misfit strain.

At temperatures below 50 K and tensile misfit strain $0 < u_m < 1.5\ \%$, a morphotropic region with PDFE+FEI+AFE state can become stable (see **Figs. 6(i)** and **6(j)**). The domain structure in this state is characterized by high-contrast $P$-domain stripes separated by thin domain walls, together with an antipolar order $A$ near the top surface, along the domain walls, and inside the $P$-domains. In this state, the magnitude of $A$ is maximal at the $P$-walls and small in the central regions of the $P$-domains.

The low-temperature FEI+PDFE state is characterized by high-contrast $P$-domain stripes separated by thin domain walls and a large antipolar order $A$ across nearly the entire film (see **Figs. 6(k)** and **6(l)**). In this state, the magnitude of $A$ is maximal at the thin $P$-domain walls.

The changes in domain configurations across the region of reentrant PDFE + AFE phases and morphotropic PDFE + FEI + AFE states, which occur under a decrease in tensile misfit strain, as shown in **Fig. 6**, reflect the phase transitions depicted in **Fig. S3.1(h)** of **Supplemental Material S3** [31].

**Figure 7** illustrates typical spatial distributions of the polar and antipolar order parameters, as well as the amplitude of the effective piezoelectric coefficient, calculated for a $CuInP_2Se_6$ film of thickness $h = 30$ nm and a thick dielectric layer $d_{\mathrm{eff}} = 10$ nm. The remaining parameters—namely, a tensile misfit strain $u_m = 1\%$ and a relatively low temperature $T = 50$ K—correspond to the morphotropic PDFE + FEI + AFE region (as predicted in **Fig. S3.1(h)** of **Supplemental Material S3** [31]). In contrast to **Fig. 6**, the initial distributions of $P(\vec{x})$ and $A(\vec{x})$ were taken as small random fluctuations. After a long relaxation time (more than $10^4$ Khalatnikov relaxation times), the spatial distributions of $P$ and $A$ did not relax to regular domain stripes, such as those shown in Figs. 6(i) and 6(j). Instead, one observes meandering and/or strongly curved, high-contrast $P$-domain walls in both the $x_1 - x_3$ cross section [**Figs. 7(a)**] and $x_1 - x_2$ cross section at the electrically-open surface of the $CuInP_2Se_6$ film [**Figs. 7(c)**]. The high-contrast $P$-domain walls manifest as “bright” domain walls in the map of effective piezoelectric coefficient $d_{33}^{eff}$ shown in **Fig. 7(e)**. A typical map of effective piezoelectric response calculated for large surface area, that resembles bright labyrinthine-type domain walls, is shown in **Fig. 7(f)**. For fixed remaining parameters, the spatial quasi-period of the labyrinthine domains is governed by the magnitude of the polarization gradient coefficient $g_{44}$, whereas the pattern type is determined by the initial random spatial distributions of $P$ and $A$ [16]. Labyrinthine patterns corresponding to different initial distributions of $P$ and $A$ are multiple degenerate metastable states, as they have nearly the same free energy. The simulated labyrinthine-type bright domain walls are in qualitative agreement with the experimentally observed, strongly curved bright domain walls of the effective piezoelectric response. [18, 19]. The physical origin of these curved bright domain walls lies in strong $P$-$A$ coupling, because the spatial positions of the high-contrast $P$-domain walls coincide with those of the low-contrast $A$-domain walls (see **Figs. 7(b)** and **7(d)**).

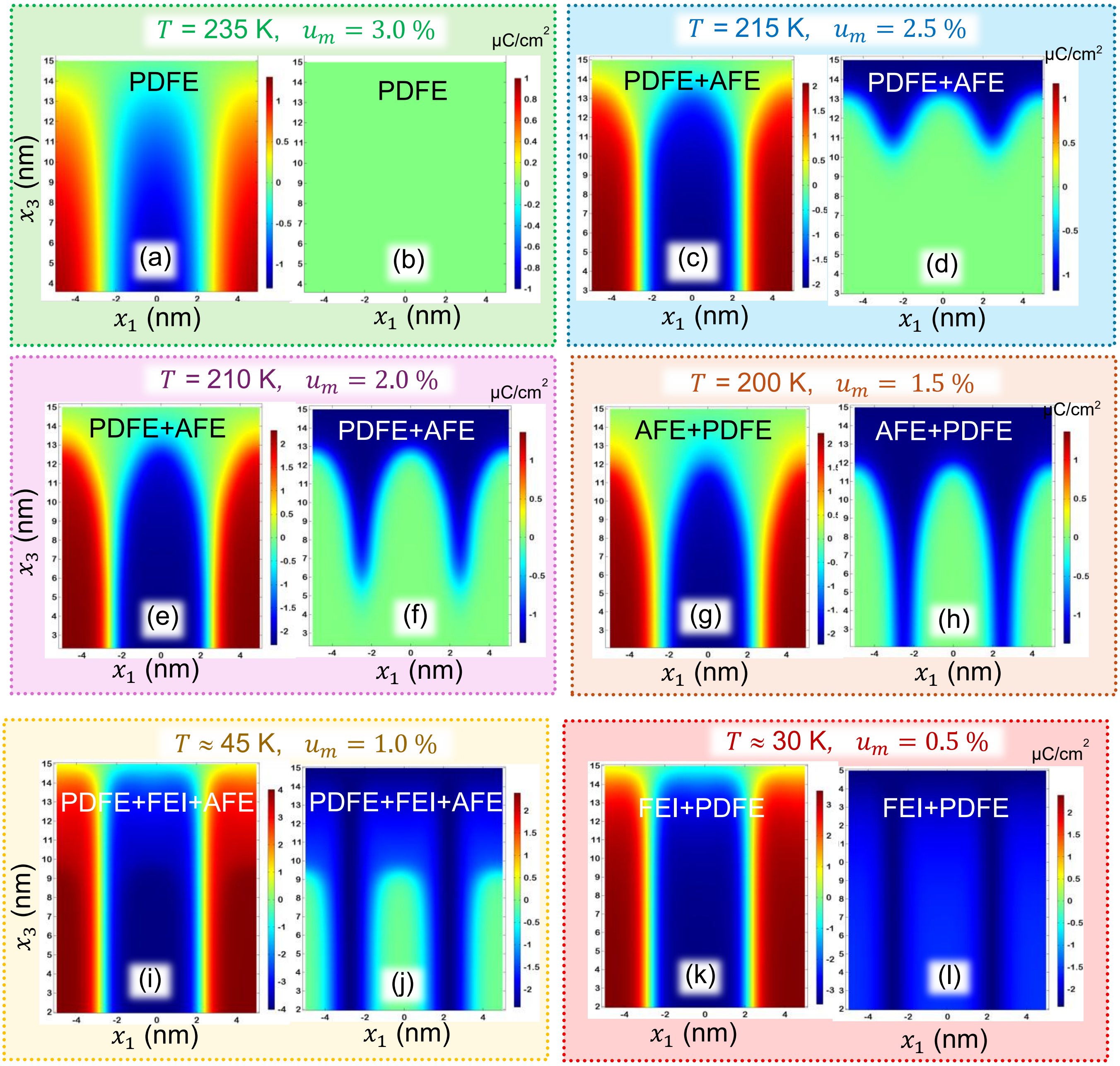

**FIGURE 6.** Spatial distributions of the polar $P$ **(a, c, e, g, i, k)** and antipolar $A$ **(b, d, f, h, j, l)** order parameters calculated for a $CuInP_2Se_6$ film of thickness $h = 30$ nm and dielectric layer thickness $d_{\mathrm{eff}} = 10$ nm; misfit strain $u_m$ and temperatures $T$ are indicated near the plots. Phase designations and remaining material parameters are the same as in **Fig. 3**. The initial distributions of $P(\vec{x})$ and $A(\vec{x})$ were taken as a superposition of periodic $P$-domain stripes and small random fluctuations.

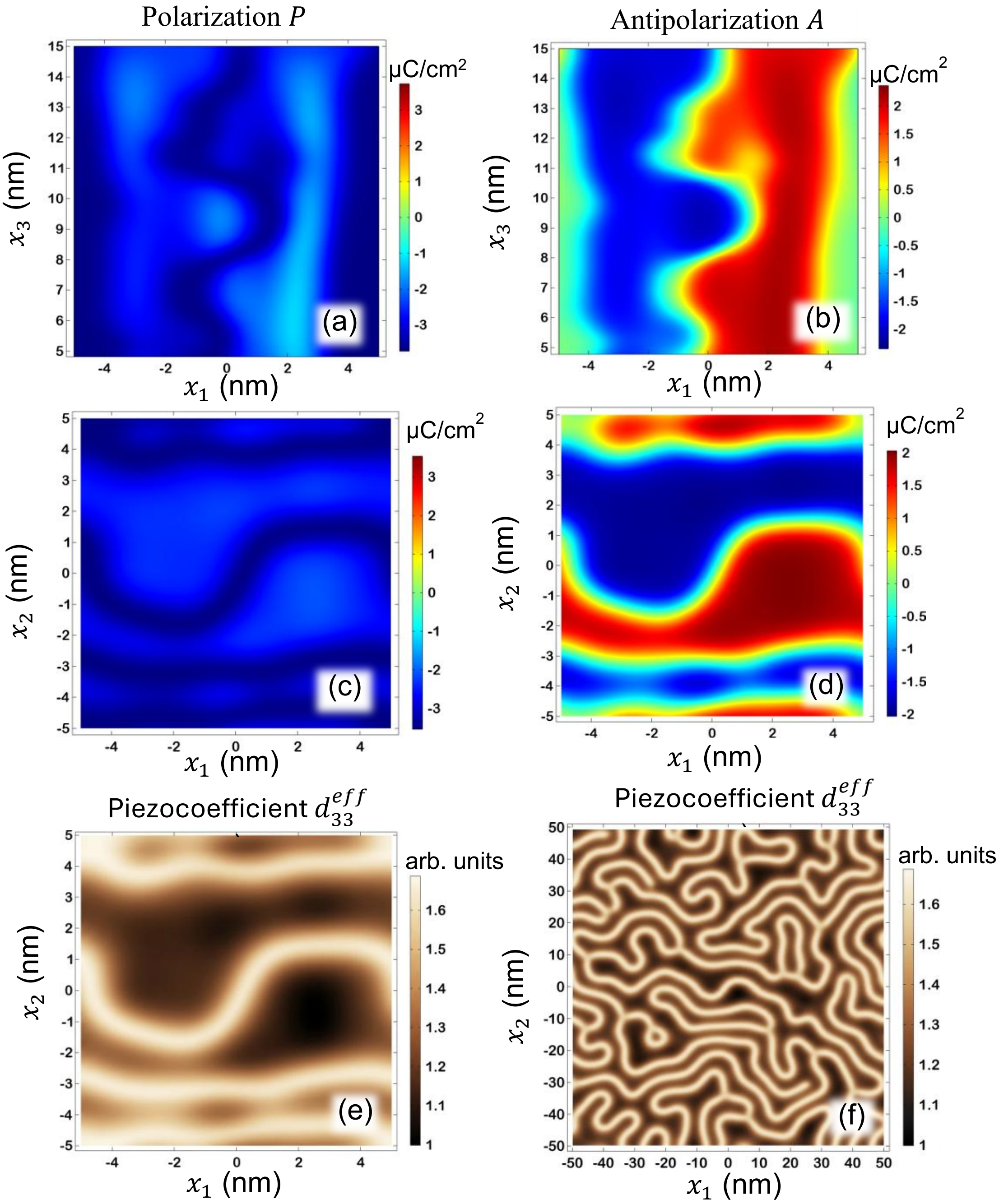

**FIGURE 7.** Spatial distributions of the polar **(a, c)** and antipolar **(b, d)** order parameters, the amplitude of effective piezoelectric coefficient $d_{33}^{eff}$ in **(e, f)** calculated for a $CuInP_2Se_6$ film of thickness $h = 30$ nm, $d_{\text{eff}} = 10$ nm, $u_m = 1\%$, $T = 50$ K, and $g_{44} = 3 \times 10^{-9}$ $\text{m}^3/\text{F}$. The initial distributions of $P(\vec{x})$ and $A(\vec{x})$ were taken as small random fluctuations.

Strong $P$–$A$ coupling inherent to $CuInP_2Se_6$ films doubles the number of manifold-degenerate labyrinthine domain patterns. A flat-well potential landscape characteristic of the PDFE+FEI+AFE state (**Figs. 8(a)** and **8(b)**) can enable quasi-continuous electric switching of the spontaneous polarization (**Figs. 8(c)** and **8(d)**) among manifold-degenerate metastable states within a deep

“trench” of the free energy, in contrast to the binary switching (between “up” and “down” states) typical of uniaxial ferroelectrics.

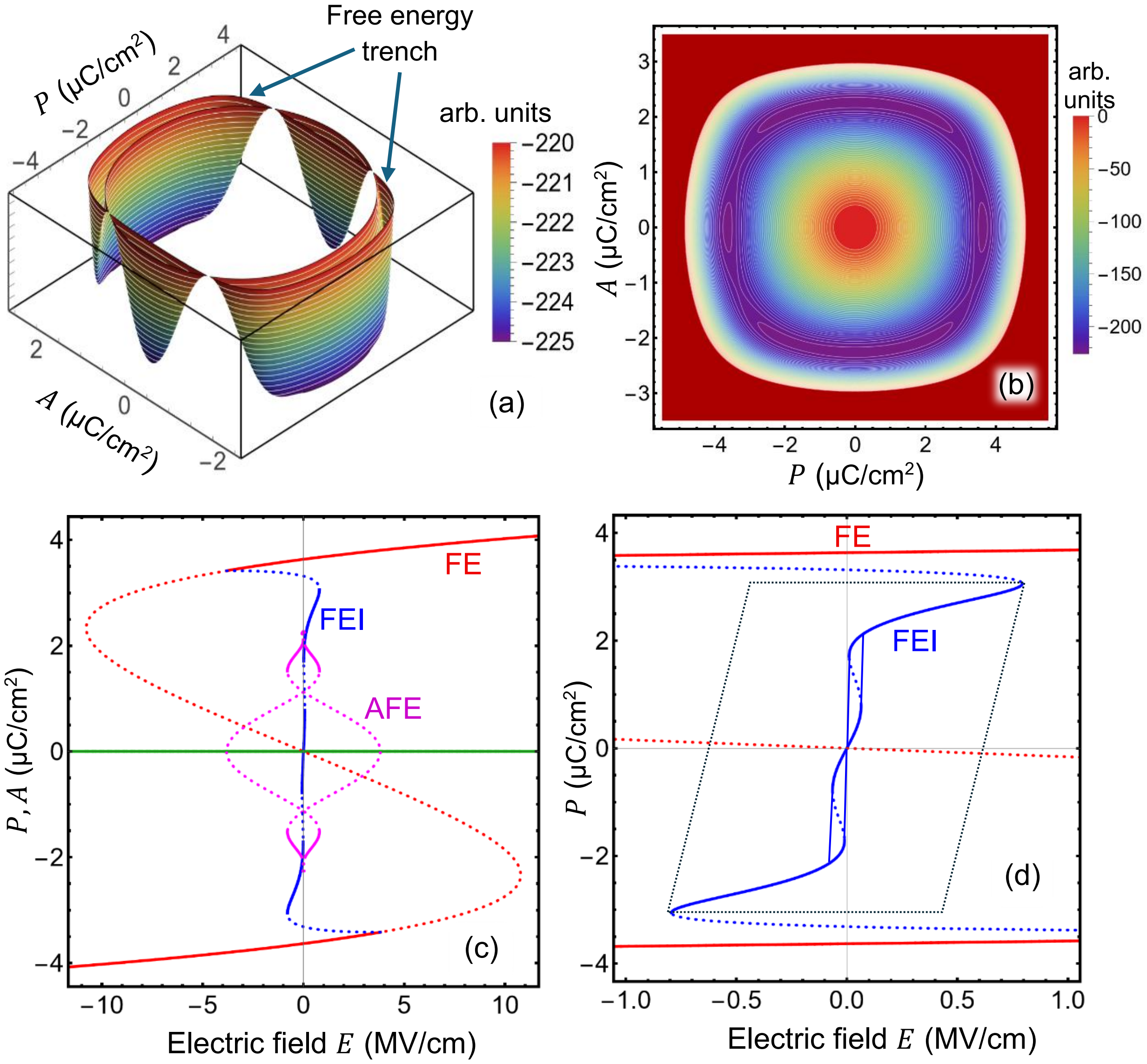

**FIGURE 8.** **(a)** Three-dimensional free-energy landscape and **(b)** corresponding contour map plotted in the $(P, A)$ order-parameter space in the morphotropic phase (MP) region. Panel (a) illustrates the free energy relief near the deep trench, whereas panel (b) shows the full map for negative free energy values. The color scale for the contour map is given in relative units, with red representing the highest energy and violet the energy minimum. **(c)** Hysteresis loops showing the dependence of the polar ($P$; red and blue curves) and antipolar ($A$; magenta and green curves) order parameters on the external electric field $E$. Solid and dashed curves correspond to stable and unstable states, respectively. **(d)** Enlarged central region of panel (c), highlighting the region of quasi-continuous electric switching of the spontaneous polarization (inside black dotted rectangle). All plots are calculated for a strained $CuInP_2Se_6$ film covered with a dielectric layer of thickness $d_{\text{eff}} = 1$ nm at an absolute temperature $T = 53$ K, film thickness $h = 25$ nm, and misfit strain $u_m = -0.8\%$. All other material parameters are identical to those in **Fig. 3**.

Consequently, labyrinthine domain structures simulated in strained $CuInP_2Se_6$ films may be promising for **advanced nonvolatile memories** that exploit the flat wells of the free-energy landscape [9, 10] in the morphotropic region with FE+FEI+AFE state to mimic quantum computing operations (see **Fig. 9(a)**).

The presence of multiple manifold-degenerate metastable domain states within an extended flat minimum or “trench” of the free-energy landscape in the morphotropic region with PDFE+FEI+AFE state fundamentally alters the operating conditions of **negative-capacitance elements** based on an “electrode–strained $CuInP_2Se_6$ film–dielectric layer–electrode” heterostructure (see **Fig. 9(b)**). In such structures, voltage amplification and effective-capacitance enhancement critically depend on how long the system can remain near regions of small or negative potential curvature without instantaneously collapsing into abrupt binary switching. Instead of a sharp jump between two polar states accompanied by pronounced hysteresis and Joule losses, a degenerate ensemble of labyrinthine domains enables smooth polarization switching and reversible domain-wall motion via local configurational rearrangements with comparable energies. As a result, the ensemble-averaged response can broaden the operating window for capacitance matching with the dielectric layer, reduce local depolarizing fields at the interfaces, and soften the threshold nonlinearity in the heterostructure. However, for practical applications in negative-capacitance elements, this manifold-degeneracy must be controlled: excessive domain-wall pinning, frequency dispersion, and stochastic drift among nearly isoenergetic domain configurations can turn the beneficial “softness” of the landscape into noise instability or degradation of the response speed and amplitude.

Moreover, manifold-degenerate labyrinthine patterns, enabling quasi-continuous electrical switching of the polarization, can support cryptographic keys [10, 40] and **neuromorphic computing** [4, 41, 42]. In strained $CuInP_2Se_6$ films, where the polar order parameter $\vec{P}$ couples to the antipolar order parameter $\vec{A}$, voltage-pulse-driven evolution of domain structures and coupled $\vec{A}$–$\vec{P}$ boundaries (as shown in **Fig. 7**) yields a quasi-analog response of the spatially averaged polarization $\langle P_s \rangle$. Because strain-driven (via the misfit strain $u_m$), size-driven (via the film thickness $h$) effects, and screening conditions (via the effective dielectric layer thickness $d_{\mathrm{eff}}$) allow one to shift phase-transition temperatures and stabilize the polydomain PDFE phase or coexisting PDFE+AFE states, the labyrinthine domains offer controllable multilevel weights, – yet nanoscale charge relaxation and thermal fluctuations constrain weight retention (see **Fig. 9(c)**). Accordingly, realistic evaluations of implementing labyrinthine domain patterns in strained $CuInP_2Se_6$ films for neuromorphic computing require linking thermodynamic LGD+FEM domain simulations with charge-relaxation, thermal-noise, and crossbar circuit models. We leave this task to future studies.

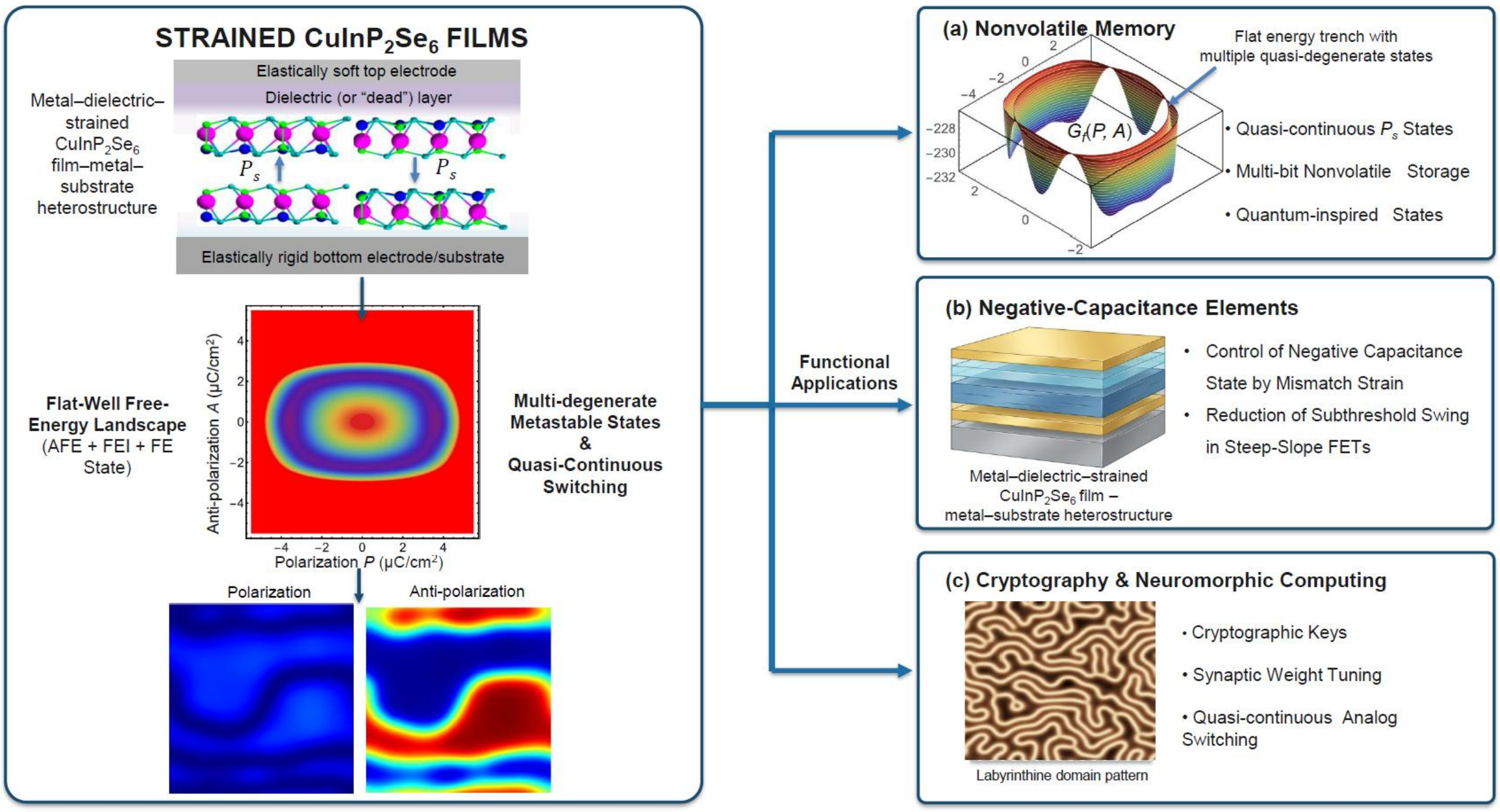

**FIGURE 9.** Schematic summary of the functional applications of manifold-degenerate labyrinthine domain patterns in strained $CuInP_2Se_6$ films. **Left**: metal–dielectric–strained $CuInP_2Se_6$ film–metal–substrate heterostructure, flat-well free-energy “trench” in the MPB region, and representative domain textures with coupled polar ($\vec{P}$) and antipolar ($\vec{A}$) order parameters enabling quasi-continuous switching among metastable states. **Right**: prospective device concepts: **(a)** nonvolatile multilevel memory, **(b)** negative-capacitance elements, and **(c)** cryptography and neuromorphic computing.

## V. Conclusions

Using the Landau–Ginzburg–Devonshire (LGD) formalism, we theoretically investigated strain- and size-driven phase transitions, reentrant phases, and morphotropic phase boundaries in epitaxial van der Waals $CuInP_2Se_6$ thin films under misfit strain. The LGD parameters were determined from literature data on the temperature dependencies of the dielectric permittivity and lattice constants, as well as reported *ab initio* estimates of the antipolar order parameter. We analyzed how misfit strain arising from film–substrate lattice mismatch and finite-size effects reshape the phase diagrams and order parameters of $CuInP_2Se_6$ films, and examined the corresponding domain configurations across reentrant phases and morphotropic regions.

Misfit strain governs the competition between polar and antipolar orderings in epitaxial $CuInP_2Se_6$ thin films. Antipolar ordering prevails under large compressive misfit strain ($u_m$ less than $-3\%$), polar ordering dominates under large tensile misfit strain ($u_m$ greater than $3\%$), and ferrielectric state, coexisting orderings, and reentrant phases and morphotropic regions emerge at small and intermediate misfit strain ($u_m$ between $-3\%$ and $3\%$), and relatively low temperatures (below 70 – 50 K). Strong repulsive biquadratic coupling ($\eta_f > 0$) and relatively large positive electrostrictive coupling ($Q_{13} > 0$) induce direct competition between $P_s$ and $A_s$: tensile strain reduces polar stiffness $\alpha_{\text{Pf}}$ and promotes $P_s$, raising the effective antipolar stiffness $\alpha_{\text{Af}} + \eta_f P_s^2$ and suppressing $A_s$, whereas compressive strain favors $A_s$ at the expense of $P_s$.

Finite-size effects control the crossover between antipolar and polar states in $\text{CuInP}_2\text{Se}_6$ films subjected to compressive misfit strain. At small thicknesses ($h$ much less than $h_d$ and $h$ much less than $10^3 d_{\text{eff}}$), antipolar ordering prevails owing to strong depolarization fields and unrelaxed compressive misfit strain, whereas polar ordering becomes dominant in thicker films ($h \geq 10^2 d_{\text{eff}}$ and $h \geq h_d$) as depolarization fields weaken and misfit strain relaxes.

At low temperatures ($T$ less than $200$ K), the combined influence of misfit strain and film thickness is governed by the interplay between elastic strain relaxation and incomplete screening. Antipolar ordering dominates at large compressive misfit strain ($u_m$ less than $-3\%$) and small thicknesses ($h$ less than $h_d$), whereas polar ordering prevails at large tensile misfit strain ($u_m$ greater than $3\%$) or in thick films ($h$ much greater than $h_d$), where strain relaxation and weakening of the depolarization field stabilize the ferroelectric phase. Across intermediate misfit strain and thicknesses, ferrielectric state emerge from this competition.

In summary, our findings clarify the interplay between mechanical boundary conditions, film thickness, and polar/antipolar orderings in $\text{CuInP}_2\text{Se}_6$ thin films and open possibilities for their strain engineering in nanoscale nonvolatile memories, negative-capacitance elements, advanced cryptography, and neuromorphic computing.

**Acknowledgements.** The work of A.N.M., E.A.E., L.Q.C. and V.G. are primary supported by the DOE Software Project on “Computational Mesoscale Science and Open Software for Quantum Materials”, under Award Number DE-SC0020145 as part of the Computational Materials Sciences Program of US Department of Energy, Office of Science, Basic Energy Sciences. V.G. also received support from the Center for 3D Ferroelectric Microelectronics Manufacturing (3DFeM2), an Energy Frontier Research Center funded by the U.S. Department of Energy, Office of Science, Office of Basic Energy Sciences Energy Frontier Research Centers program under Award Number DE-SC0021118 towards experiments on the proximity effect that motivated this study. Y.M.V. and A.N.M. also acknowledge support from the Horizon Europe Framework Programme (HORIZON-TMA-MSCA-SE), project № 101131229, Piezoelectricity in 2D-materials: materials, modeling, and applications (PIEZO 2D). Y.M.V. also acknowledges support from the Ministry of Education and Science of Ukraine, project no. 0125U001555 “Low-dimensional chalcogen phosphates for nanoenergy and highly integrated heterostructures”.

**Authors' contribution.** A.N.M., R.R. and D.R.E. generated the idea of research. A.N.M. formulated the problem, suggested mathematical model, analyzed obtained results and wrote the manuscript draft. E.A.E. wrote the codes and performed numerical modeling. Y.M.V., M.A. S., V.G., L.Q.C. and D.R.E. worked on results explanation and manuscript improvement.

**AI disclosure.** During the preparation of this manuscript, the authors used Google Gemini solely to improve the language and readability of the text. After using this tool, the authors reviewed and edited the text as needed and take full responsibility for the content.

# SUPPLEMENTAL MATERIALS

## Supplement S1. Determination of Landau expansion parameters for bulk $CuInP_2Se_6$ accounting for polar and antipolar ordering

The layered $CuInP_2Se_6$ and $CuInP_2S_6$ crystals exhibit ferrielectric-like polar ordering because, within a given formula unit, the net electric dipole arises from competing antiparallel contributions of the copper and indium cationic sublattices. The trigonal unit cell of $CuInP_2Se_6$ contains two structural layers with one formula unit per layer (characterized by local dipoles $\vec{P}^{(1)}$ and $\vec{P}^{(2)}$), whereas the monoclinic structure of $CuInP_2S_6$ accommodates two formula units per layer within the unit cell. Noncollinear or unequal antiparallel contributions of the Cu and In sublattices, which can vary independently with temperature, pressure, or composition, and differ between formula units, underlie the ferrielectric classification of $CuInP_2(S,Se)_6$. In this work, we refer to a polar state with noncollinear (or unequal antiparallel) formula-unit dipoles $\vec{P}^{(1)}$ and $\vec{P}^{(2)}$ of different magnitudes as ferrielectric, whereas collinear alignment of $\vec{P}^{(1)} \approx \vec{P}^{(2)}$ corresponds to a ferroelectric (or collinearly compensated) state. In the paraelectric phase, $CuInP_2Se_6$ adopts the trigonal space group $\bar{3}m$, and substituting sulfur for selenium in $CuInP_2(Se_xS_{1-x})_6$ drives a morphotropic phase transition near $x \approx 0.2$ toward a monoclinic $C2/c$-type structure. In this work, we classify the region of coexisting polar and antipolar domains as a morphotropic region.

The LGD free energy of a homogeneous bulk uniaxial ferroelectric-antiferroelectric system takes the following form:

$$\Delta F = \left(\frac{\alpha_P}{2} - (\sigma_1 Q_{13} + \sigma_2 Q_{23} + \sigma_3 Q_{33})\right) P_3^2 + \left(\frac{\beta_P}{4} - (\sigma_1 Z_{133} + \sigma_2 Z_{233} + \sigma_3 Z_{333})\right) P_3^4 + \frac{\gamma_P}{6} P_3^6 - P_3 E_3 + \frac{\eta}{2} P_3^2 A^2 + \frac{\alpha_A}{2} A^2 + \frac{\beta_A}{4} A^4 + \frac{\gamma_A}{6} A^6. \tag{S1}$$

Here we choose the polar axis along $X_3$ and consider only a single polarization component $P_3$. In Eq. (S1), we assume that the coefficients of the quadratic order-parameter terms depend on temperature as $\alpha_P = \alpha_{PT}(T - T_C)$ and $\alpha_A = \alpha_{AT}(T - T_A)$, where $T_C$ and $T_A$ are the Curie temperatures associated with the polar and antipolar order parameters, respectively. The coefficients $\beta_{P,A}$ and $\gamma_{P,A}$ may also depend on temperature. The quantities $\sigma_i$ denote stress-tensor components in Voigt notation, and the electrostrictive coefficients $Q_{ij}$ and $Z_{ijk}$ may likewise be temperature dependent.

The polar and antipolar order parameters at zero stress satisfy the equations:

$$\alpha_P P_3 + \beta_P P_3^3 + \eta\, P_3 A^2 + \gamma_P P_3^5 = E_3, \tag{S2a}$$

$$\alpha_A A + \beta_A A^3 + \eta\, P_3^2 A + \gamma_A A^3 = 0. \tag{S2b}$$

Experimentally measured temperature-dependent spontaneous polarization is unavailable for $CuInP_2Se_6$. The only available reference value is the zero-temperature polarization $P_3(T \to 0) = P_0 \approx 2.5\ \mu\text{C/cm}^2$ obtained from *ab initio* calculations by Song *et al.* [43]. At the same time, the temperature dependence of the dielectric permittivity has been reported by many authors [44] and can be expressed as:

$$\varepsilon_{FE} = \varepsilon_b + \frac{1}{\varepsilon_0\left(\alpha_P + 3\beta_P P_3^2 + 5\gamma_P P_3^4\right)}. \tag{S3}$$

The dielectric permittivity in the PE phase is given by:

$$\varepsilon_{PE} = \varepsilon_b + \frac{1}{\varepsilon_0 \alpha_{PT}(T - T_C)} = \varepsilon_b + \frac{C_{CW}}{T - T_C}. \tag{S4}$$

Here we introduce the background permittivity $\varepsilon_b$ and the Curie-Weiss constant of the paraelectric phase, $C_{CW}$. Next, we use Eq. (S4) to fit experimental results for the inverse dielectric permittivity in the PE phase (i.e., above the transition temperature) to determine the background permittivity, Curie temperature, and Curie–Weiss constant (see the blue curve in **Fig. S1.1**). Using these values together with Eqs. (S2b) and (S3), we obtain the remaining parameters by fitting the inverse dielectric permittivity in the FE phase with Eq. (S3) (see the red curve in **Fig. S1.1**). The complete set of free-energy expansion coefficients is summarized in **Table S1**.

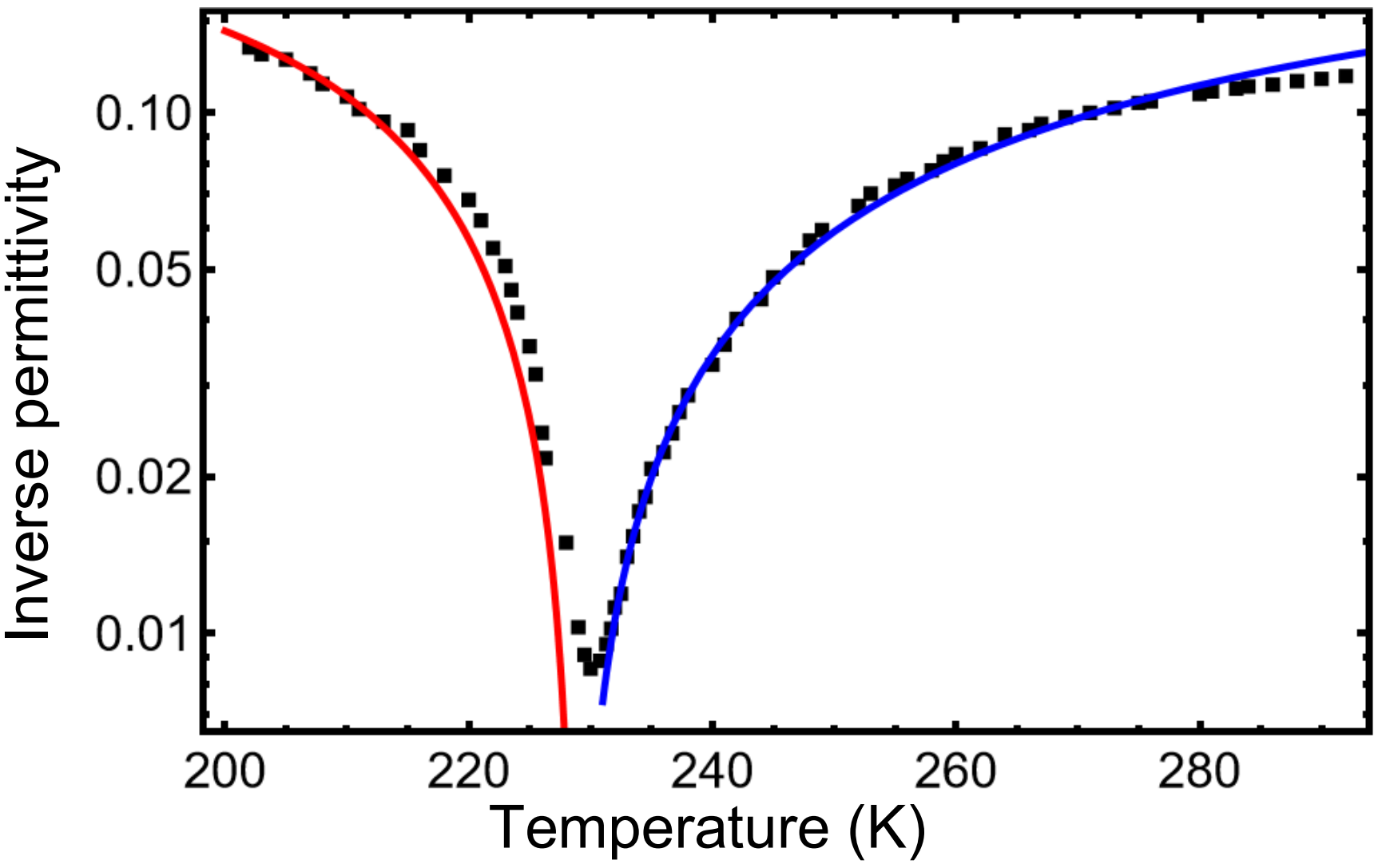

**FIGURE S1.1**. Temperature dependence of the inverse dielectric permittivity of bulk $CuInP_2Se_6$. Symbols show experimental results from Ref. [44], and curves show fits from the LGD model. The solid red and dotted blue curves correspond to fits for the ferroelectric and paraelectric phases, respectively. The fitting parameters

for the blue curve are $\varepsilon_b = 3.15$, $T_C = 228.8$ K, and $C_{\mathrm{CW}} = 292.2$ K. The remaining fitting parameters are listed in **Table S1**.

**Table S1.** LGD parameters for bulk $CuInP_2Se_6$

| **Coefficient** | **Units** | **Numerical value** |
| --- | --- | --- |
| $\varepsilon_b$ | dimensionless | 3.15 |
| $\alpha_{PT}$ | $C^{-2}\cdot m\ J/K$ | $3.867 \times 10^{8}$ |
| $T_C$ | K | 228.8* |
| $\beta_P$ | $C^{-4}\cdot m^5 J$ | $1.819 \times 10^{13}$ |
| $\gamma_P$ | $C^{-6}\cdot m^9 J$ | $2.193 \times 10^{16}$ |
| $\alpha_{AT}$ | $C^{-2}\cdot m\ J/K$ | $8.640 \times 10^{8}$ |
| $T_A$ | K | 222** |
| $\beta_A$ | $C^{-4}\cdot m^5 J$ | $-3.271 \times 10^{12}$ |
| $\gamma_A$ | $C^{-6}\cdot m^9 J$ | $5.616 \times 10^{17}$ |
| $\eta$ | $C^{-4}\cdot m^5 J$ | $> 1.24 \times 10^{14}$** |
| $Q_{i3}$ | $C^{-2}\cdot m^4$ | $Q_{13} = Q_{23} = 0.846$, $Q_{33} = 2.670$ |
| $Z_{i3}$ | $C^{-2}\cdot m^4$ | $Z_{13} = Z_{23} \approx 0$, $Z_{33} \approx 0$ *** |
| $g_{ij}$ | $m^3/F$ | $g_{33} = 9 \times 10^{-10}$, $g_{44} = 3 \times 10^{-9}$ |

*Absolute temperature $T$ is used.

**Estimate.

***Due to macroscopic compensation of electrostrictive strain from neighboring unit cells with opposite dipole moments.

The parameters of the free energy in Eq. (S1) associated with the AFE phase of $CuInP_2Se_6$ can be obtained from the dependence of the AFE-phase energy on the antipolar order parameter (displacement) calculated by Song *et al.* [43]. We use the following expression for the AFE-phase energy:

$$\Delta F_{AFE} = \frac{\alpha_A}{2} A^2 + \frac{\beta_A}{4} A^4 + \frac{\gamma_A}{6} A^6 \tag{S5}$$

The fit to the free energy using Eq. (S5) is shown in **Fig. S1.2**.

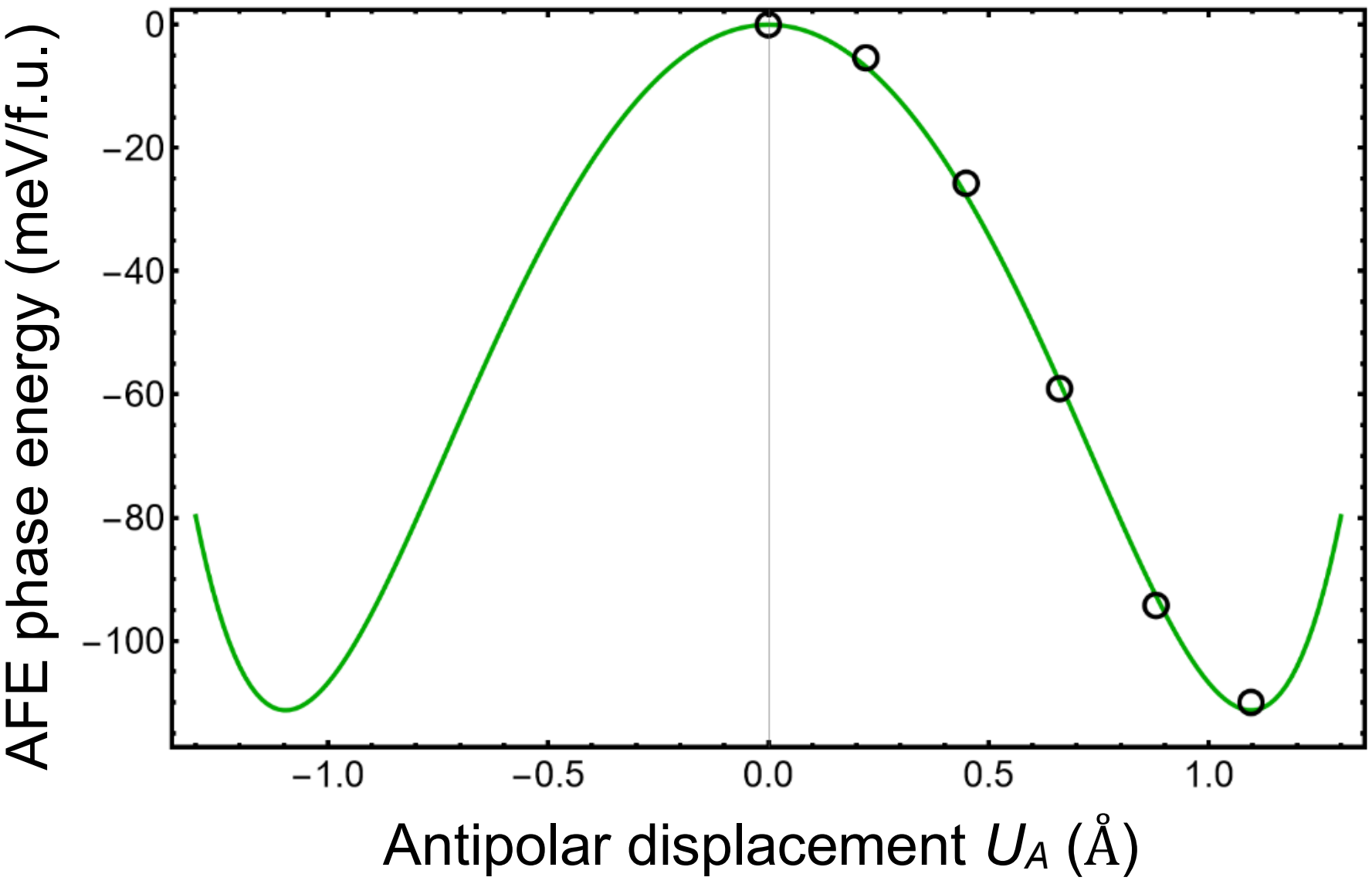

**FIGURE S1.2**. Dependence of the free energy of the antiferroelectric phase of bulk $CuInP_2Se_6$ on the antipolar displacement $U_A$. Symbols show *ab initio* results from Song *et al.* [43], and the solid curve shows the fit to the LGD model in Eq. (S5). Fitting parameters are listed in **Table S1**.

The effective charge $Z$ of the polar and antipolar displacements $U_P$ and $U_A$ determines the amplitudes of the FE and AFE order parameters:

$$P = \frac{q\, Z\, U_P}{V_{f.u.}}, \qquad A = \frac{q\, Z\, U_A}{V_{f.u.}}. \tag{S6}$$

Here $q$ is the elementary charge, and $V_{\text{f.u.}} = 472 Å^3$ is the formula-unit volume at low temperatures. Song *et al.* [43] estimated the zero-temperature polarization $P_0 \approx 2.5\ \mu\text{C/cm}^2$ for the displacement $U_P = 1.13 Å$, which allows us to estimate $Z \approx 0.654$.

The values of the electrostrictive constants $Q_{13} = Q_{23}$ and $Q_{33}$ can be extracted from experimentally measured temperature and pressure dependences of the dielectric permittivity, and they also determine the spontaneous strain that appears in the FE phase due to spontaneous polarization. This strain contributes to the thermal expansion and temperature dependence of the lattice constants as follows:

$$a = 6.397(1 + 1.404 \times 10^{-6}(T - 250))(1 + Q_{13}P_3^2), \tag{S7a}$$

$$c = 13.340(1 + 30.84 \times 10^{-6}(T - 250))(1 + Q_{33}P_3^2). \tag{S7b}$$

Here the first factors correspond to the lattice constants in the PE phase (linear thermal expansion), which were determined from the temperature dependences above 230 K taken from Bourdon *et al.* [45] in the temperature range 130–500 K (see **Table S2** and **Figure S1.3**).

**Table S2**. Lattice constants of $CuInP_2Se_6$ at various temperatures from Ref. [46]

| Temperature (K) | 100 | 180 | 250 |
| --- | --- | --- | --- |
| $a$ (Å) | 6.402(2) | 6.410(8) | 6.397(1) |
| $c$ (Å) | 13.319(6) | 13.337(20) | 13.340(5) |

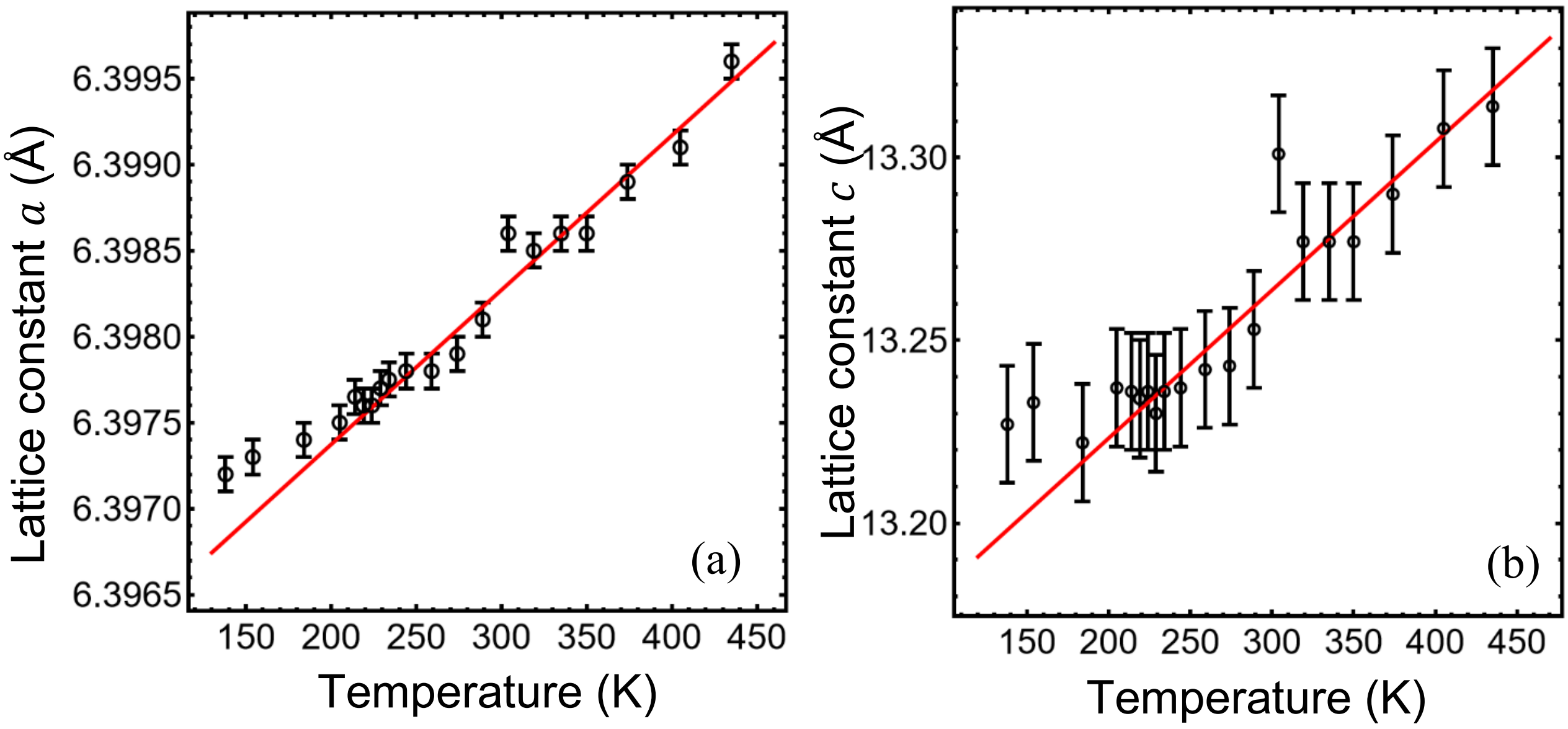

**FIGURE S1.3.** Temperature dependences of the lattice constants $a$ **(a)** and $c$ **(b)**. Symbols show experimental data from Ref. [45], and red lines show the linear thermal expansion at high temperatures (in the PE phase).

## Supplement S2. Polydomain ferroelectric states

The full LGD free energy $G$ is the sum of a Landau–Devonshire expansion in the second, fourth, and sixth powers of the polar ($\vec{P}$) and antipolar ($\vec{A}$) order parameters ($G_b$), a gradient energy contribution ($G_g$), an electrostatic contribution ($G_{\mathrm{el}}$), the elastic and electrostrictive energies ($G_{\mathrm{es}}$), and a surface energy ($G_S$). The functional $G$ takes the form [47]:

$$G[\vec{P}, \vec{A}, \sigma_{ij}] = G_b + G_g + G_{el} + G_{es} + G_S, \tag{S8a}$$

$$G_b = \int_V d^3r \left( a_i P_i^2 + a_{ij} P_i^2 P_j^2 + a_{ijk} P_i^2 P_j^2 P_k^2 + b_i A_i^2 + b_{ij} A_i^2 A_j^2 + b_{ijk} A_i^2 A_j^2 A_k^2 + \eta_{ij} P_i^2 A_j^2 \right), \tag{S8b}$$

$$G_{grad} = \int_V d^3r \frac{g_{ijkl}}{2} \left( \frac{\partial P_i}{\partial x_j} \frac{\partial P_k}{\partial x_l} + \frac{\partial A_i}{\partial x_j} \frac{\partial A_k}{\partial x_l} \right), \tag{S8c}$$

$$G_{el} = -\int_V d^3r \left( P_i E_i + \frac{\varepsilon_0 \varepsilon_b}{2} E_i E_i \right) - \frac{\varepsilon_0}{2} \int_D d^3r \left( \varepsilon_{ij}^e E_i E_j \right), \tag{S8d}$$

$$G_{es} = -\int_V d^3r \left( \frac{s_{ijkl}}{2} \sigma_{ij} \sigma_{kl} + Q_{ijkl} \sigma_{ij} P_k P_l + Z_{ijkl} \sigma_{ij} A_k A_l \right), \tag{S8e}$$

$$G_S = \frac{1}{2} \int_S d^2r \left( a_{ij}^{(S)} P_i P_j + b_{ij}^{(S)} A_i A_j \right). \tag{S8f}$$

Here, $\vec{P} = (0, 0, P)$ and $\vec{A} = (0, 0, A)$, $\sigma_{ij}$ are the elastic stresses, $g_{ijkl}$ are the gradient-energy components, $\varepsilon_b$ is the isotropic background permittivity, and $\varepsilon_0$ is the vacuum permittivity. The integrals $\int_V d^3 r (\ldots)$, $\int_S d^2 r (\ldots)$, and $\int_D d^3 r (\ldots)$ denote integration over the film volume $V$, the film surfaces $S$, and the dielectric (or dead) layer $D$, respectively.

The time-dependent LGD equations for the $\vec{P}$ and $\vec{A}$ are the following:

$$\Gamma \frac{\partial P_i}{\partial t} = -\frac{\delta}{\delta P_i} G[\vec{P}, \vec{A}, \sigma_{ij}], \quad \Gamma \frac{\partial A_i}{\partial t} = -\frac{\delta}{\delta A_i} G[\vec{P}, \vec{A}, \sigma_{ij}]. \tag{S9a}$$

Here, $\Gamma$ is the Khalatnikov coefficient.

Elastic stresses satisfy the equation of mechanical equilibrium in the computation region, and elastic equations of state relating the stresses $\sigma_{ij}$ and strains $u_{ij}$ follow from the variation of the free energy with respect to elastic stress, namely:

$$\frac{\partial \sigma_{ij}}{\partial x_j} = 0, \quad s_{ijkl}\sigma_{ij} + Q_{ijkl}P_k P_l + Z_{ijkl}A_k A_l = u_{ij}. \tag{S9b}$$

The electric field components $E_i = -\partial\varphi/\partial x_i$, where the electric potential $\varphi$ obeys a Poisson-type equation inside the $CuInP_2Se_6$ film and the Laplace equation in the dielectric layer (or gap):

$$\varepsilon_0 \varepsilon_b \frac{\partial^2}{\partial x_i^2} \varphi(\vec{x}) = \frac{\partial P_k(\vec{x})}{\partial x_k}, \qquad 0 < x_3 < h, \tag{S9c}$$

$$\varepsilon_0 \frac{\partial}{\partial x_i} \left[ \varepsilon_{ij}^e \frac{\partial}{\partial x_j} \varphi(\vec{x}) \right] = \frac{\partial P_k(\vec{x})}{\partial x_k}, \quad h < x_3 < h + d. \tag{S9d}$$

Natural boundary conditions are imposed on the order parameters, namely $\left. \frac{\partial P}{\partial x_3} \right|_{x_3=0,h} = 0$ and $\left. \frac{\partial A}{\partial x_3} \right|_{x_3=0,h} = 0$, meaning that the surface energy vanishes ($a_{ij}^{(S)} = b_{ij}^{(S)} = 0$). The elastic boundary conditions correspond to a fixed in-plane misfit strain at the bottom surface ($u_{11}|_{x_3=0} = u_{22}|_{x_3=0} = u_m$) and a mechanically free top surface ($\sigma_{3i}|_{x_3=h} = 0$). The electric boundary conditions correspond to a grounded bottom electrode at $x_3 = 0$ and an effective dielectric gap of thickness $d_{\text{eff}}$ between the upper surface of the film at $x_3 = h$ and the top electrode at $x_3 = h + d$. Note that $d_{\text{eff}} \cong \frac{\varepsilon_e}{\varepsilon_b} d$.

Using the direct variational method to renormalize the LGD free-energy coefficients in Ref. [48], we derived approximate 2D solutions for the out-of-plane polarization $P(x_1, x_3)$ and electric potential $\varphi_f(x_1, x_3)$ in the PE phase as well as in single-domain ferroelectric (SDFE) and shallow polydomain ferroelectric (PDFE) states. Adapted to the considered geometry, the trial functions take the following form:

$$P(x_1, x_3) \approx \bar{P} + 2\delta P \cos(kx_1) \left[ \cos(\xi x_3) + \frac{\xi \sin(\xi h)}{\mu \sinh(\mu h)} \cosh(\mu x_3) \right], \tag{S10a}$$

$$\varphi_f(x_1, x_3) \approx \frac{d_{\text{eff}}\, x_3}{\varepsilon_0 \varepsilon_b (d_{\text{eff}} + h)} \bar{P} + \frac{2\delta P}{\varepsilon_0 \varepsilon_b} \cos(kx_1) \left[ \frac{\xi}{\xi^2 + k^2} \sin(\xi x_3) + \frac{\sin(\xi h)}{\sinh(\mu h)} \frac{\xi}{\mu^2 - k^2} \sinh(\mu x_3) \right]. \tag{S10b}$$

Here $\overline{P}$ is the polarization $P_3$ averaged over the volume of the $CuInP_2Se_6$ film, $\delta P$ is the amplitude of the polarization inside domains, and $k$ is the wavenumber of the domain structure. We have $\overline{P} = 0$ in the PDFE and AFE phases, as well as in the PE phase without an applied electric field, whereas $\delta P = 0$ in the PE phase and SDFE states. The quantities $\overline{P}$ and $\delta P$ can be nonzero in other states. Equations (S10) contain hyperbolic functions, which arise from solving the LGD equation with natural boundary conditions and the Poisson equation for the electric potential with appropriate boundary conditions. Note that the trial function for polarization in Eq. (S10a) satisfies the natural boundary conditions for polarization, namely $\left.\frac{\partial P_3}{\partial x_3}\right|_{x_3=0.h} = 0$. The trial function for the electric potential in Eq. (S.10b) satisfies the boundary condition for a grounded electrode at $x_3 = 0$, while the continuity of the dielectric displacement at $x_3 = h$ is satisfied by an appropriate choice of the parameter $\xi$. The constant $\mu$ is determined from the LGD equation [48].

Approximate expressions for the positive size-dependent parameter $\xi$ and the positive constant $\mu$ are:

$$\xi \approx \frac{k}{\sqrt{\left(\frac{2}{\pi}kh\right)^2 + \frac{h}{d_{\text{eff}}}}}, \qquad \mu \approx \sqrt{\frac{1}{\varepsilon_0 \varepsilon_b g_{33}}}. \tag{S10c}$$

The parameter $\sqrt{\varepsilon_0 \varepsilon_b g_{33}} \approx 0.16$ nm is governed by the depolarization field and is therefore much smaller than the out-of-plane lattice constant ($\approx 1.3$ nm). The threshold value $k_{\text{cr}}$, corresponding to the onset of domain formation, can be written in a relatively simple form:

$$k_{cr} \approx \frac{\pi}{2h}\sqrt{\frac{h}{h_{cr}} - 1}, \qquad h_{cr} = \left(\frac{1}{l_{cx}} - \frac{1}{d_{\text{eff}}}\right)^{-1}, \tag{S10d}$$

where the small parameter $l_{cx} = \frac{\pi}{2}\sqrt{\varepsilon_0 \varepsilon_b g_{44}}$ acts as a correlation length along the transverse direction $x_1$. According to Eq. (S10), the critical thickness $h_{cr}$ of the $CuInP_2Se_6$ film is determined by the effective thickness of the dielectric layer $d_{\text{eff}}$ and the correlation length $l_{cx}$.

The PDFE state can exist in the temperature range $T < T_{\text{PDFE}}$, where $T_{\text{PDFE}}$ is the instability temperature of this state, given by the approximate expression [48]:

$$T_{PDFE} = \tilde{T}_C - \frac{g_{44}}{\alpha_{PT}}\frac{\pi^2}{4h}\left(\frac{2}{l_{cx}} - \frac{1}{h} - \frac{1}{d_{\text{eff}}}\right) = \tilde{T}_C - \frac{g_{44}}{\alpha_{PT}}\frac{\pi^2}{4h}\left(\frac{4}{\pi\sqrt{\varepsilon_0 \varepsilon_b g_{44}}} - \frac{1}{h} - \frac{1}{d_{\text{eff}}}\right). \tag{S11}$$

The temperature $\tilde{T}_C = T_C + \frac{4Q_{13}u_m^*}{\alpha_{PT}(s_{11}+s_{12})}$. From Eq. (S10d), the PE–PDFE transition can occur only if the thickness $h$ exceeds the critical thickness, $h > h_{\text{cr}}$. For $h < h_{\text{cr}}$, the PE–SDFE transition may occur at the temperature $T_{\text{SDFE}} = \tilde{T}_C - \frac{d_{\text{eff}}}{\alpha_T \varepsilon_0 \varepsilon_b (d_{\text{eff}}+h)}$. For $h \gg h_{\text{cr}}$, the transition to the SDFE state occurs gradually as $h$ increases.

**Table S3**. Temperatures $T$ and misfit strain $u_m$ for the free-energy landscapes (1) of the 25 nm thick $CuInP_2Se_6$ film shown in **Fig. 2.**

| Part of **Fig. 2** | Phases/states | Temperature $T$ (K) | Misfit $u_m$ (%) |
|---|---|---|---|
| (a) | PE | 230.0 | -0.75 |
| (b) | AFE | 220.0 | -0.75 |
| (c) | FEI | 1.0 | -2.40 |
| (d) | “shallow” FE | 230.0 | +2.00 |
| (e) | FE+AFE | 190.0 | 0.00 |
| (f) | FEI+FE | 30.0 | -0.75 |
| (g) | FEI+AFE | 4.5 | -3.00 |
| (h) | AFE+FEI+FE | 60.5 | -0.75 |

## Supplement S3. Phase diagrams calculated for different screening conditions

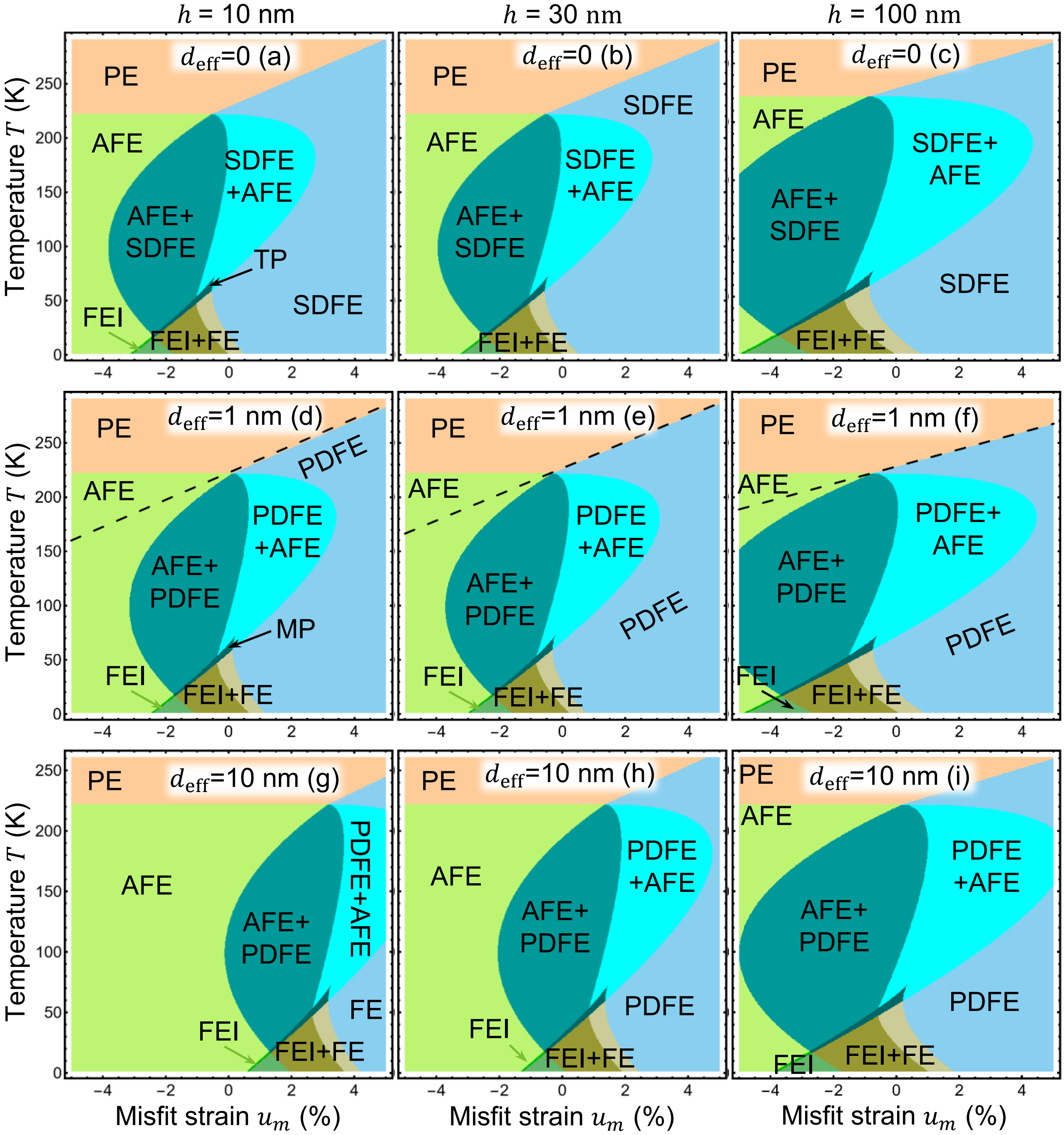

**FIGURE S3.1**. Phase diagrams as functions of misfit strain $u_m$ and absolute temperature $T$ calculated for different $CuInP_2Se_6$ film thicknesses $h = 10$ nm [parts **(a), (d)**, and **(g)**], 30 nm [parts **(b), (e)**, and **(h)**], and 100 nm [parts **(c), (f)**, and **(i)**], as well as different effective dielectric layer thicknesses $d_{eff} = 0$ [parts **(a), (b),** and **(c)**], 1 nm [parts **(d), (e)**, and **(f)**], and 10 nm [parts **(g), (h)**, and **(i)**]. The black dashed curve in parts (d, e, f) marks the boundary between the PDFE and PE phases. Regions of coexisting stable and metastable phases in parts (a) and (b) are denoted by SDFE + AFE (or PDFE + AFE), AFE + SDFE (or AFE + PDFE), FEI +

SDFE (or FEI + PDFE), and SDFE + FEI (or PDFE + FEI), where the first phase listed is globally stable and the second phase is metastable within a given region. The label “TP” (or “MP”) denotes the three-phase coexistence region of FE + FEI + AFE phases. Material parameters for bulk $CuInP_2Se_6$ are listed in **Table S1**, and the critical thickness for dislocation formation is $h_d = 100$ nm.

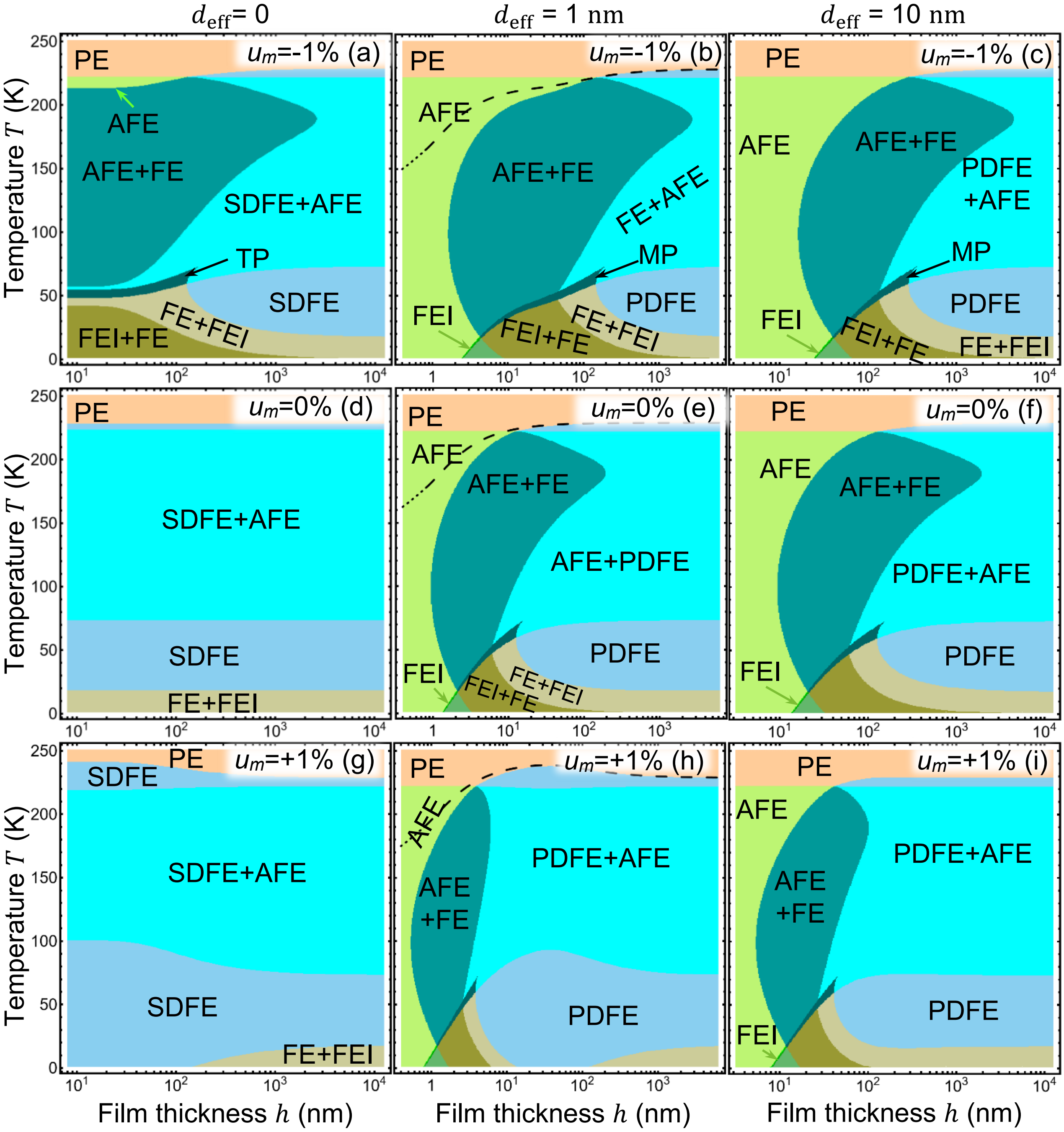

**FIGURE S3.2.** Phase diagrams as functions of $CuInP_2Se_6$ film thickness $h$ and absolute temperature $T$ calculated for different effective dielectric layer thicknesses $d_{eff} = 0$ [parts **(a), (d),** and **(g)**], 1 nm [parts **(b), (e),** and **(h)**], and 10 nm [parts **(c), (f),** and **(i)**], as well as misfit strain $u_m = -1\%$ [parts **(a), (b)**, and **(c)**], 0% [parts **(d), (e)**, and **(f)**], and 1% [parts **(g), (h)**, and **(i)**]. Phase designations and material parameters are the same as in **Fig. S3.1**.

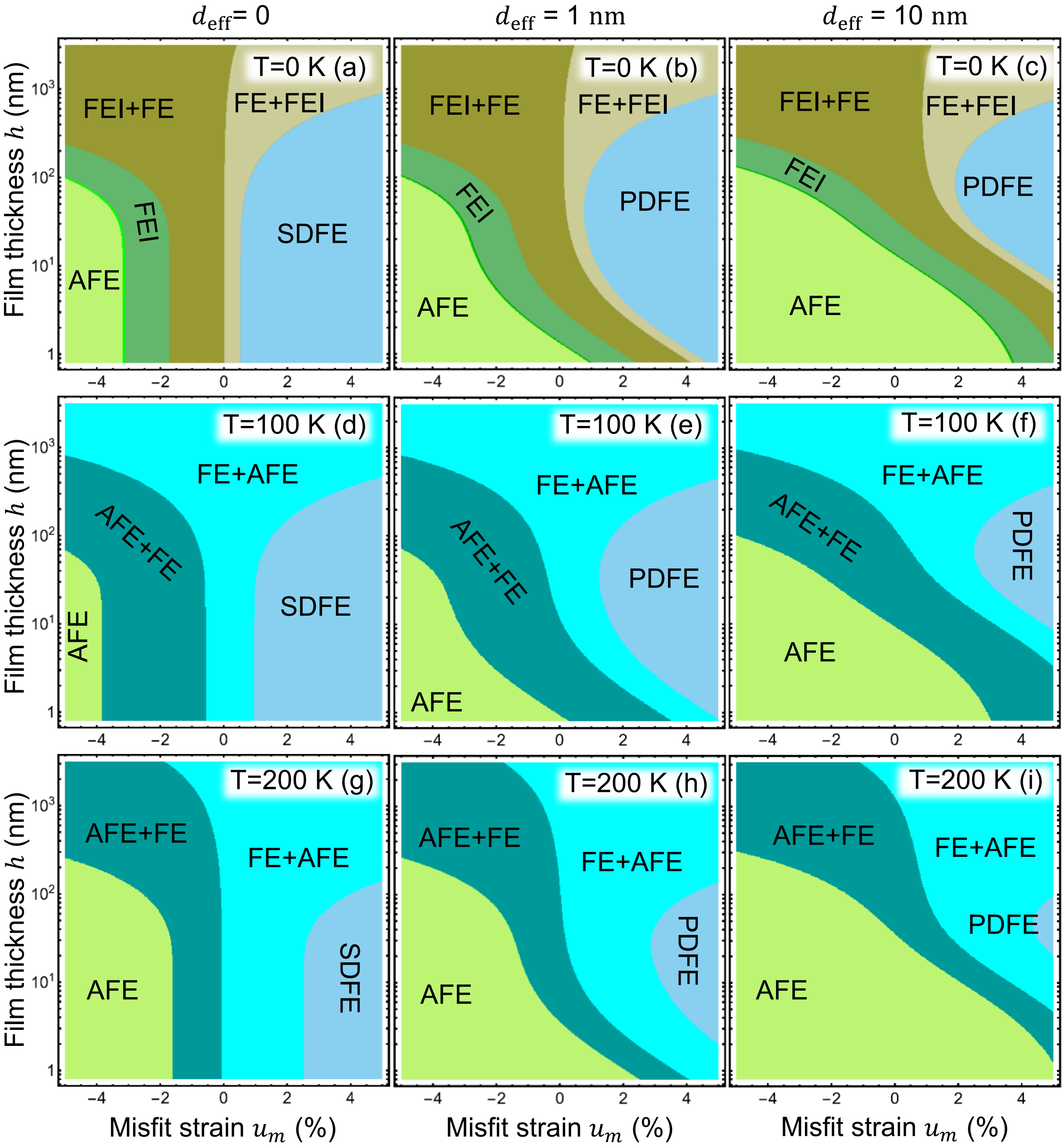

**FIGURE S3.3.** Phase diagrams as functions of misfit strain $u_m$ and thickness $h$ of a $CuInP_2Se_6$ film calculated for different effective dielectric layer thicknesses $d_{\text{eff}} = 0$ [parts **(a), (d)**, and **(g)**], 1 nm [parts **(b), (e),** and **(h)**], and 10 nm [parts **(c), (f),** and **(i)**], as well as absolute temperatures $T = 0$ K [parts **(a), (b)**, and **(c)**], 100 K [parts **(d), (e),** and **(f)**], and 200 K [parts **(g), (h),** and **(i)**]. Phase designations and material parameters are the same as in **Fig. S3.1.**

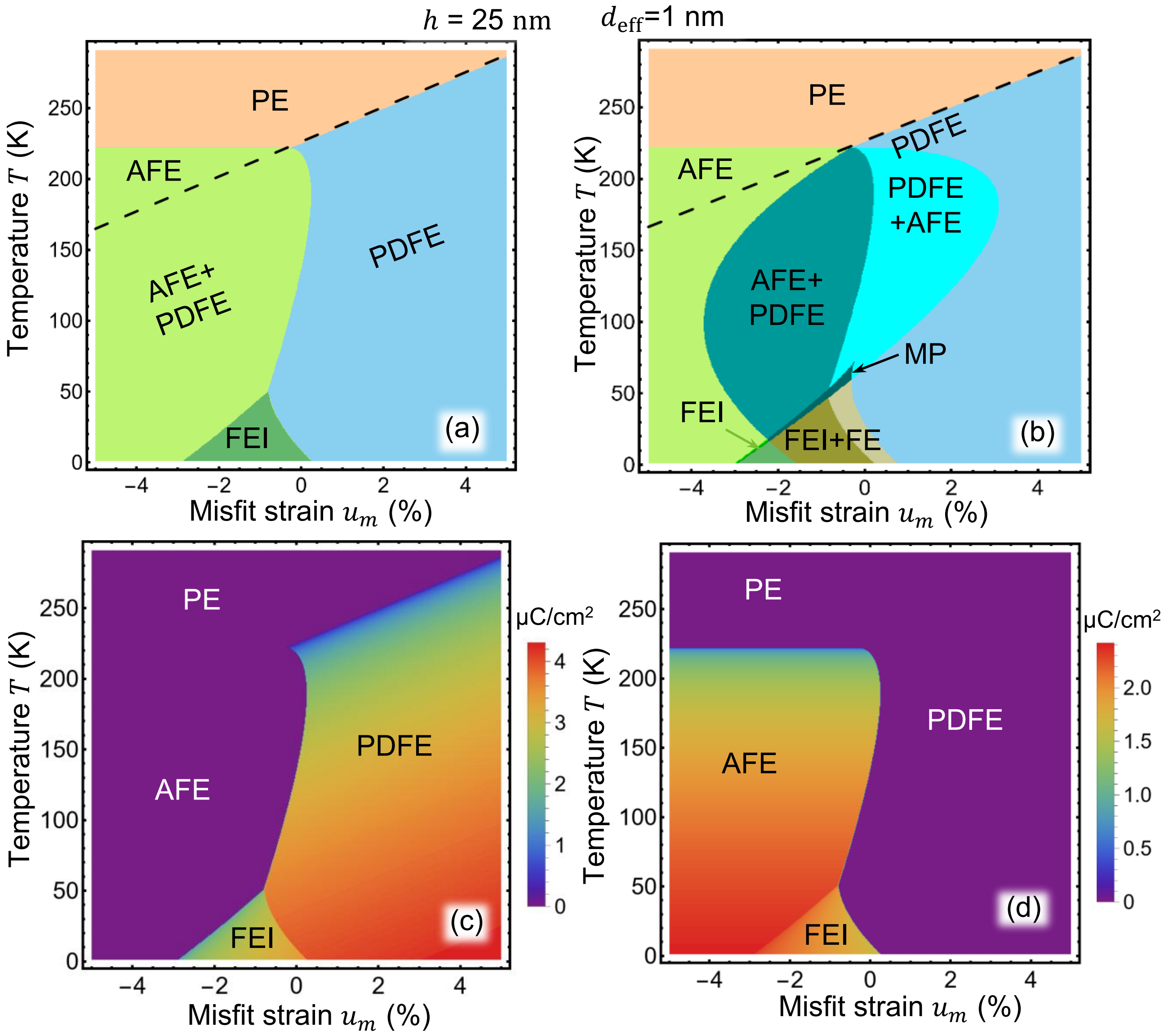

**FIGURE S3.4.** Phase diagrams showing globally stable phases [part **(a)**] and both stable and metastable phases [part **(b)**], together with the magnitudes of the stable polar [part **(c)**] and antipolar [part **(d)**] order parameters as functions of absolute temperature $T$ and misfit strain $u_m$. Plots are calculated for a $CuInP_2Se_6$ film of thickness $h = 25$ nm and an effective dielectric layer thickness $d_{eff} = 1$ nm. Metastable states are not shown in parts (a), (c), and (d). Phase designations and material parameters are the same as in **Fig. S3.1.**

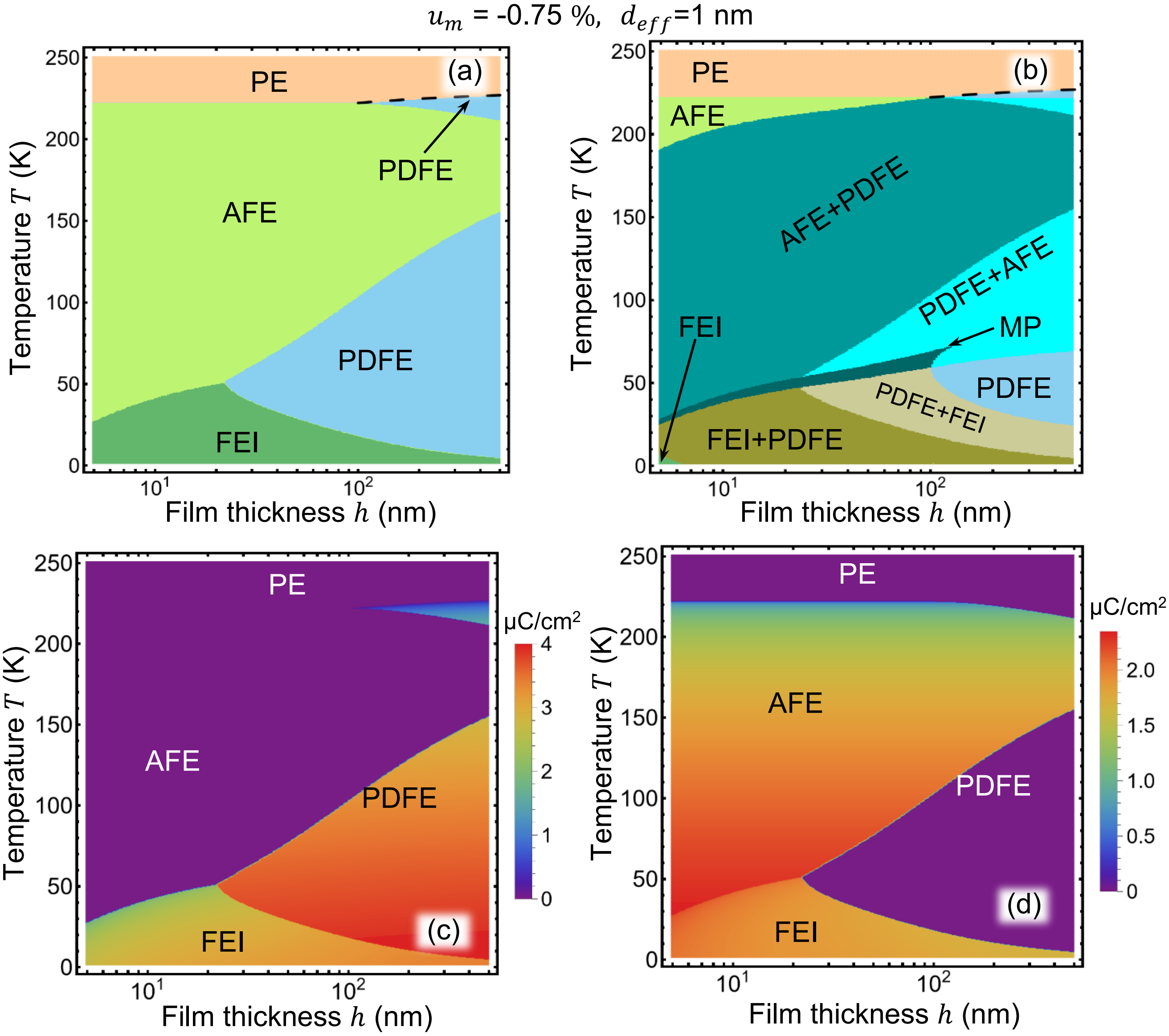

**FIGURE S3.5.** Phase diagrams showing globally stable phases [part **(a)**] and both stable and metastable phases [part **(b)**], together with the magnitudes of the stable polar [part **(c)**] and antipolar [part **(d)**] order parameters as functions of $CuInP_2Se_6$ film thickness $h$ and absolute temperature $T$. Plots are calculated for misfit strain $u_m = -0.75$ % and an effective dielectric layer thickness $d_{\text{eff}} = 1$ nm. Metastable states are not shown in parts (a), (c), and (d). Phase designations and material parameters are the same as in **Fig. S3.1.**

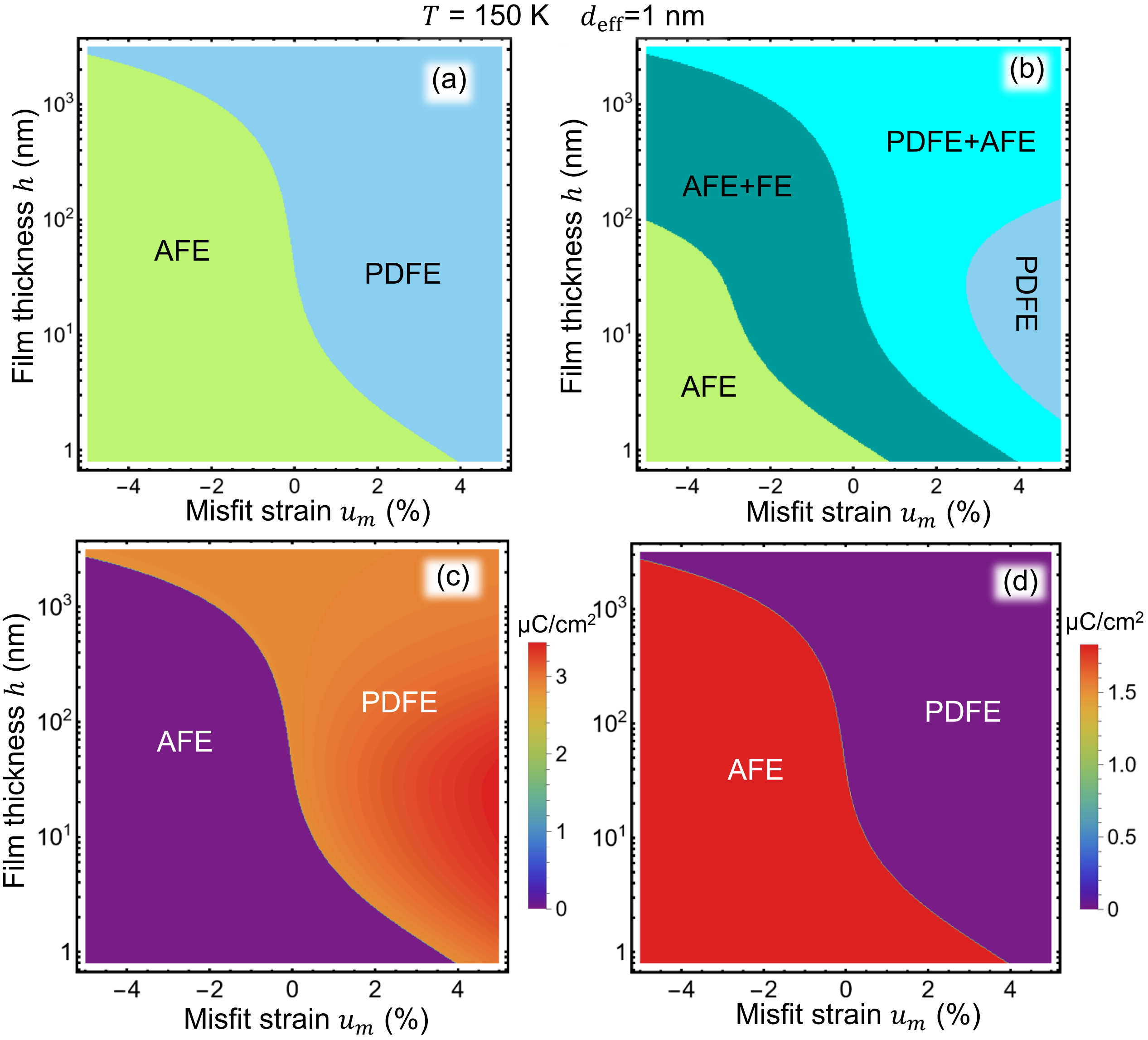

**FIGURE S3.6.** Phase diagrams showing globally stable phases [part **(a)**] and both stable and metastable phases [part **(b)**], together with the magnitudes of the stable polar [part **(c)**] and antipolar [part **(d)**] order parameters as functions of $CuInP_2Se_6$ film thickness $h$ and misfit strain $u_m$. Plots are calculated for an absolute temperature $T = 150$ K and an effective dielectric layer thickness $d_{\mathrm{eff}} = 1$ nm. Metastable states are not shown in parts (a), (c), and (d). Phase designations and material parameters are the same as in **Fig. S3.1.**